\documentclass[english,twocolumn,superscriptaddress]{revtex4-2}
\usepackage{amsmath}

\usepackage{newtxtext}
\usepackage{newtxmath}
\usepackage[T1]{fontenc}
\usepackage[latin9]{inputenc}
\usepackage{graphicx}  
\usepackage{float}

\makeatletter
\usepackage{bbm}
\usepackage{hyperref}
\usepackage{xcolor}
\definecolor{BSHGreen}{RGB}{0, 100, 0}
\hypersetup{
    colorlinks=true,
    linkcolor=BSHGreen,
    citecolor=BSHGreen,
    urlcolor=BSHGreen
}
\usepackage{booktabs}
\usepackage{multirow}
\usepackage{tabularray}
\usepackage{cleveref}
\crefname{equation}{Eq.}{Eqs.}
\crefname{figure}{Fig.}{Figs.}
\crefname{table}{Tab.}{Tabs.}
\crefname{section}{Sec.}{Secs.}
\crefname{appendix}{Appendix}{Appendices}
\Crefname{appendix}{Appendix}{Appendices}

\DeclareMathOperator{\diag}{diag}

\DeclareMathOperator{\Tr}{Tr}
\DeclareMathOperator{\sdim}{sdim}
\DeclareMathOperator{\str}{str}
\DeclareMathOperator{\Str}{Str}

\newcommand{\tsg}{\widetilde{\sigma}}
\newcommand{\ttheta}{\widetilde{\theta}}

\newcommand{\ii}{\mathrm{i}}
\newcommand{\ee}{\mathrm{e}}
\newcommand{\dd}{\mathrm{d}}
\newcommand{\cc}{\mathrm{c}}
\newcommand{\RA}{\mathrm{RA}}
\newcommand{\BF}{\mathrm{BF}}
\newcommand{\tr}{\mathrm{tr}}
\newcommand{\bb}{\mathrm{bb}}
\newcommand{\ff}{\mathrm{ff}}
\newcommand{\fb}{\mathrm{fb}}
\newcommand{\fbi}{\mathrm{bf}}
\newcommand{\T}{\mathrm{T}}
\newcommand{\Sp}{\mathrm{Sp}}
\newcommand{\OO}{\mathrm{O}}
\newcommand{\SO}{\mathrm{SO}}
\newcommand{\SpO}{\mathrm{SpO}}
\newcommand{\np}{\mathrm{np}}
\newcommand{\reg}{\mathrm{reg}}
\newcommand{\Arg}{\mathrm{Arg}}

\newcommand{\ZZ}{\mathbb{Z}}
\newcommand{\RR}{\mathbb{R}}
\newcommand{\CC}{\mathbb{C}}
\newcommand{\EE}{\mathbb{E}}
\newcommand{\Id}{\mathbbm{1}}
\newcommand{\DD}{\mathcal{D}}
\newcommand{\MM}{\mathscr{M}}
\newcommand{\kt}{\mathfrak{t}}

\makeatother

\usepackage{babel}
\begin{document}
\title{Nonperturbative Scaling Theory of Anderson Localization in Two-Dimensional Symplectic Systems}
\author{Shi-Hao Bi}
\address{Department of Physics and State Key Laboratory of Optical Quantum
Matter, The University of Hong Kong, Pokfulam Road, Hong Kong, China}
\author{Bo Fu}
\address{School of Sciences, Great Bay University, Dongguan 523000, China}

\author{Shun-Qing Shen}
\email{sshen@hku.hk}
\address{Department of Physics and State Key Laboratory of Optical Quantum
Matter, The University of Hong Kong, Pokfulam Road, Hong Kong, China}
\date{\today}

\begin{abstract}
Understanding the metal--insulator transition
in two-dimensional symplectic systems (class AII) remains a
longstanding challenge since 1980s. Here, we develop a scaling theory of
Anderson localization in these systems by combining perturbation theory with a semiclassical analysis of instantons
in the nonlinear $\sigma$ model. Gaussian fluctuations about the instanton
saddle reproduce the one-loop weak-antilocalization correction to the
conductivity, suggesting that the same running conductivity governs both
the perturbative flow and the instanton action. The $\mathbb{Z}_2$
topological term determines the sign of the instanton correction to this
common perturbative flow, giving rise to distinct localization regimes
for $\theta=0$ and $\theta=\pi$. For $\theta=\pi$, such as an odd number of  massless Dirac fermions, nonperturbative instanton contributions reinforce the perturbative delocalization flow, 
stabilizing a robust topological symplectic metallic phase.
Conversely, for $\theta=0$, such as a diffusive Rashba electron gas, the competition between perturbative delocalization
and nonperturbative localization drives a metal-insulator transition
at a finite critical conductivity $\sigma_{\cc}\sim\mathscr{O}(1)$. 
These results pave the way for a unified field-theoretic description of Anderson criticality and delocalization in two-dimensional systems with symplectic symmetry.
\end{abstract}

\maketitle
\section{Introduction}
\label{sec:intro}

Anderson localization shows how coherent multiple scattering can suppress
diffusion and localize electronic states in a disordered system
\cite{Anderson1958:PR,Thouless1974:PhysRep,GangofFour1979:PRL,Bergmann1984:PhysRep,Chakravarty1986:PhysRep,PALee1985:RMP,Efros1985:EEIDS,Efetov1996:SUSY,Akkermans2007:MesoscopicPhysics,Mirlin2008:RMP,50YoAL}.
In two dimensions, the fate of electronic transport depends crucially on
symmetry. For noninteracting electrons in the orthogonal class, arbitrarily
weak disorder ultimately produces localization \cite{GangofFour1979:PRL}. In the symplectic class
(AII), time-reversal symmetry with $\mathcal{T}^{2}=-1$ and broken
spin-rotation symmetry instead give rise to weak antilocalization
\cite{HLN1980:PTP}. The resulting positive interference correction to the
conductivity supports a metallic phase, while sufficiently strong disorder
can drive a metal-insulator transition. This competition makes
two-dimensional symplectic systems a natural setting for investigating
how localization emerges beyond the weak-disorder regime.

The existence and critical properties of the two-dimensional symplectic Anderson transition have been extensively investigated numerically \cite{Evangelou1987:JPC,Evangelou1995:PRL,Fastenrath1991:PhysA,Fastenrath1992:PhysA,Asada2002:PRL,Asada2004:PRB,Obuse2007:PRB,Obuse2008:PRB_1,Obuse2010:PRB_2,Kobayashi2012:IJMPC,Yamakage2013:PRB,WangC2015:PRL,Markos2006:JPA,ChenWW2019:PRB,Schweitzer1997:JPC,Minakuchi1998:PRB,Yakubo1998:PRB}. The discovery of quantum spin Hall insulators, which generically belong to class AII, has renewed interest in localization transitions in this symmetry class, prompting studies of disorder and transport in these systems \cite{Onoda2007:PRL,Li2009:PRL,Groth2009:PRL,Kobayashi2010:PRB,Ryu2010:NJP-QSH,Yamakage2011:JPSJ,Yamakage2013:PRB,Prodan2011:PRB,Beenakker2012:PRB,Lu2018:NJP}. Numerical studies of their bulk metal-insulator transitions \cite{Obuse2007:PRB,Obuse2008:PRB_1,Kobayashi2012:IJMPC,Yamakage2011:JPSJ,Yamakage2013:PRB} have found critical exponents consistent with those of conventional, topologically trivial symplectic systems, such as time-reversal-invariant Rashba electron gases \cite{ChenWW2019:PRB}, the Ando model \cite{Fastenrath1991:PhysA,Markos2006:JPA}, and $\mathrm{SU}(2)$ hopping models \cite{Asada2002:PRL,Asada2004:PRB,WangC2015:PRL}. This consistency supports a common bulk universality class and motivates two related theoretical questions: how can an analytical description connect weak antilocalization in the metallic regime to the disorder-driven localization transition, and how does topology influence the conductivity flow?

\begin{figure}
\centering
\includegraphics[width=8.5cm]{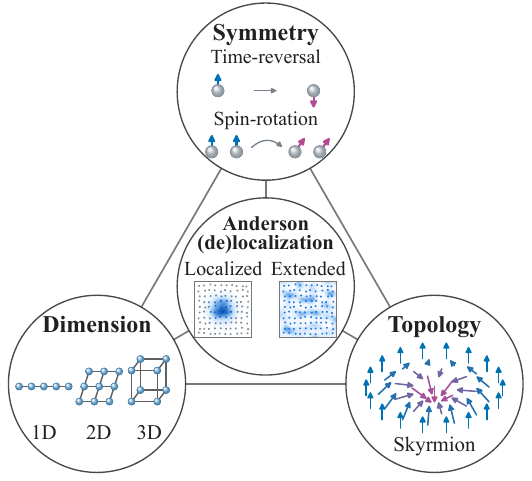}
\caption{Key ingredients governing Anderson (de)localization. Spatial dimensionality determines how waves explore a disordered sample, while symmetries, particularly time-reversal and spin-rotation symmetry, govern interference between scattering paths. Topology, illustrated here by a skyrmion texture, can further influence wave transport and localization. The central panel schematically contrasts localized and extended wave-intensity distributions.}
\label{fig:AL}
\end{figure}

The nonlinear $\sigma$ model (NL$\sigma$M) provides a field-theoretic
framework for addressing these questions. In its replica \cite{Wegner1979:ZPB,Schfer1980:ZPB,Wegner1980:PhysRep,Wegner1989:NPB,Efetov1980:JETP,McKane1981:AP} or supersymmetric formulation \cite{Efetov1983:AdvPhys,Efetov1996:SUSY}, the slow diffusive modes of a disordered electronic system
are described by a matrix field defined on a homogeneous space, and their 
long-distance transport is governed by renormalization-group (RG) flow
\cite{Efetov1980:JETP,Wegner1980:PhysRep,Hikami1985:PTPS,Hikami1990:PhysA,Hikami1992:PTPS}.
The symmetry constraints that underlie the tenfold
classifications determine the target manifold of this field theory
\cite{Dyson1962:JMP,Zirnbauer1996:JMP,AZ1997:PRB,Mirlin2008:RMP,Ryu2010:NJP,Chiu2016:RMP}.
Its topology, in turn, determines which topological terms and nontrivial
field configurations are allowed. Dimensionality, symmetry, and topology
thus enter the localization problem through complementary aspects of
the effective field theory, epitomizing their profound confluence and 
intricate interplay, as illustrated in \cref{fig:AL}.

Perturbative RG captures weak antilocalization but encounters a limitation
when extrapolated toward the symplectic Anderson transition. Defining
$\beta(\sigma)=\dd\ln\sigma/\dd\ln L$, where $\sigma$ is the dimensionless
longitudinal conductivity and $L$ is the running length scale, the
five-loop expansion obtained by Hikami reads \cite{Hikami1992:PTPS}
\begin{equation}
\beta_{\mathrm{p}}(\sigma)
=\frac{1}{\pi\sigma}
-\frac{3\zeta(3)}{4(\pi\sigma)^{4}}
-\frac{27\zeta(4)}{64(\pi\sigma)^{5}}
+\mathscr{O}\left(\sigma^{-6}\right).
\label{eq:Hikami-5-loop}
\end{equation}
Here $\zeta$ denotes the Riemann zeta function. A formal extrapolation of
this truncated expression gives a fixed point at
$\sigma_{\cc}\approx0.349$ and, from the slope
$\partial\beta_{\mathrm{p}}/\partial\ln\sigma|_{\sigma_{\cc}}=1/\nu$,
a localization-length exponent $\nu\approx0.331$.
These estimates lie outside the controlled large-conductivity regime.
They also differ substantially from representative numerical estimates of the critical conductivity, $\sigma_{\cc}\approx1.40$--$1.42$ \cite{Markos2006:JPA,ChenWW2019:PRB}, and the critical exponent, $\nu\approx2.75$--$2.8$ \cite{Fastenrath1991:PhysA,Fastenrath1992:PhysA,Asada2002:PRL,Asada2004:PRB,Obuse2007:PRB,Obuse2008:PRB_1,Kobayashi2012:IJMPC,Yamakage2013:PRB,WangC2015:PRL,Markos2006:JPA,ChenWW2019:PRB}.
This discrepancy motivates a nonperturbative treatment of contributions 
that are inaccessible to a finite perturbative expansion in inverse conductivity.

The integer quantum Hall effect provides a guiding example of how such
contributions can alter localization physics. Bulk localization stabilizes
the Hall plateaus, while transitions between them involve a diverging
localization length at the center of the Landau subband
\cite{IQHE1980:PRL,Khmelnitskii1983:JETFLett,Pruisken1983:PRL,HPWei1986:PRB,HPWei1988:PRL,Pruisken1988:PRL,Huckestein1995:RMP,Pruisken2010}.
In Pruisken's field theory, a topological $\theta$ term distinguishes
inequivalent configurations, and instantons generate nonperturbative
contributions to the coupled flow of the longitudinal and Hall
conductivities
\cite{Pruisken1984_0:NPB,Pruisken1984_1:NPB,Pruisken1984_2:NPB,Pruisken1984_3:NPB,Pruisken1987_1:NPB,Pruisken1987_2:NPB,Pruisken2005:AP}.
This mechanism suggests examining how topologically nontrivial
configurations modify transport in class AII, where the topological
structure is discrete.

The class-AII NL$\sigma$M admits a $\ZZ_{2}$ topological term, with
allowed topological angles $\theta=0$ and $\pi$ modulo $2\pi$
\cite{Ostrovsky2007:PRL,Ostrovsky2007:EPJS,Furusaki2007:PRL}.
The two choices assign opposite relative signs to contributions from
topologically nontrivial configurations. Conventional two-dimensional
symplectic metals, such as a diffusive Rashba electron gas, are described
by $\theta=0$. The nontrivial choice $\theta=\pi$ occurs for an odd number
of massless Dirac cones, as realized on the surface of a three-dimensional
strong topological insulator
\cite{Zhang2009:NatPhys,Shan2010:NJP,Shen2017:TI,Fu2024:NC}.
Numerical studies of disordered massless Dirac fermions also demonstrate
the importance of topology for delocalization
\cite{Bardarson2007:PRL,Nomura2007:PRL}.
Both choices of $\theta$ belong to symmetry class AII; their distinction
lies in the topological weight of the field configurations.

Several nonperturbative approaches have already established the importance
of this topological structure
\cite{Fendley2001,Fendley2001:PRB,Ostrovsky2007:PRL,Ostrovsky2007:EPJS,Furusaki2007:PRL}.
A Wess--Zumino--Witten (WZW) construction provides a representation of the
discrete topological term
\cite{Konig2013:PRB,Wess1971:PLB,Witten1983:NPB,Witten1984:CMP},
while a description in terms of $\ZZ_{2}$ vortex defects relates their fugacity
to localization and the distinction between insulating phases
\cite{FuLiang2012:PRL}.
Within an instanton treatment, the central transport calculation is to
determine the weight of a nontrivial saddle, including its fluctuations
and collective-coordinate measure, and to extract its contribution to
the conductivity flow. This provides a concrete route for connecting
the discrete topological term to the competition between metallic
transport and localization.

In this work, we calculate the leading instanton contribution to the
two-dimensional class-AII NL$\sigma$M in the supersymmetric formalism,
building on semiclassical methods developed for the unitary class
\cite{Pruisken2005:AP,Tian2016:PRB}.
We construct the instanton configurations of the supermatrix field,
evaluate Gaussian fluctuations around a single-instanton saddle, and
integrate over its collective coordinates. The fluctuation calculation
reproduces the one-loop weak-antilocalization renormalization, providing
a consistency check between the perturbative and instanton sectors.
Combining the fluctuation weight, zero-mode measure, and conductivity
response then yields the leading nonperturbative RG correction.
A concise account of these results and their physical implications
is presented in the companion Letter
\cite{Bi2026:CompanionLetter}.

The remainder of the paper is organized as follows.
We outline the central problem and summarize our main findings
in \cref{sec:MainResults}. The theoretical framework and
semiclassical instanton calculation are developed in
\cref{sec:top-AII,sec:NonPerturbative-AII}, respectively.
In \cref{sec:RGE-AII}, we derive the RG equation and examine
its implications for localization and delocalization in
two-dimensional symplectic systems. We conclude in
\cref{sec:Discussion} by discussing the scope and limitations
of our approach and directions for future research.
To aid readability and for ease of reference, the main symbols and 
notational conventions used throughout this paper are summarized 
in \cref{app:Dictionary,app:fluctuation-action}.

\section{Problem and Main Results}
\label{sec:MainResults}

The tenfold classification organizes disordered fermionic systems
into ten Altland--Zirnbauer symmetry classes
\cite{Zirnbauer1996:JMP,AZ1997:PRB}. In two spatial
dimensions, the compact target manifolds of the NLS$\sigma$Ms
in classes A, AII, CII, C, and D possess nontrivial second
homotopy groups in the stable-rank limit \cite{Ryu2010:NJP}, allowing topologically
distinct smooth field configurations. In this work, we focus
on class AII and investigate how these configurations affect
localization and conductivity scaling.

\subsection{Description of the Problem}

An analytical description of the two-dimensional symplectic Anderson
transition requires understanding how localization can emerge despite
the weak-antilocalization tendency at large conductivity.
The effective field theory is the NL$\sigma$M, which admits replica
and supersymmetric formulations; here we adopt the latter.
Its constrained supermatrix field $Q$, satisfying $Q^{2}=\Id$,
describes the slow diffuson and Cooperon modes of the disordered system.
In the conventions used throughout this work, the action reads
\begin{equation}
S[Q]=-\frac{\sigma}{16}\Str\left(\nabla Q\right)^{2}
+\eta\Str\left(\Lambda Q\right)
+\ii\theta N[Q],
\label{eq:problem-action}
\end{equation}
where $\sigma$ is the bare dimensionless longitudinal conductivity,
$\eta>0$ is an infrared regulator, and $\Lambda$ denotes the saddle point. 
Here, $\str X=\tr X_{\bb}-\tr X_{\ff}$ denotes the internal
supertrace in boson--fermion ordering, and
$\Str X\equiv\int\dd^{2} \boldsymbol{x}\,\str X(\boldsymbol{x})$ includes
the flat spatial integral, with $\boldsymbol{x}=(x,y)$ and
$\dd^{2} \boldsymbol{x}\equiv\dd x\,\dd y$.
The trace conventions are summarized
in \cref{app:Spaces-Labels-Elementary-Operations}.
The configuration parity $N[Q]\in\{0,1\}$
couples to the discrete topological angle $\theta=0$ or $\pi$,
distinguishing the conventional and topological theories.
Renormalization of this action determines the conductivity flow at
long distances. At one loop, the positive interference correction
produces weak antilocalization. Although extrapolation of the
higher-loop expansion can yield a finite-conductivity fixed point,
this occurs outside the controlled large-conductivity regime and
does not provide a quantitatively reliable description of the
transition, as discussed in \cref{eq:Hikami-5-loop}.
This limitation motivates examining nonperturbative contributions
that are inaccessible to a finite-order expansion in inverse
conductivity.

Topology provides a natural direction for this investigation.
Its influence on infrared behavior is illustrated by studies of
Haldane's conjecture \cite{Haldane1983:PLA,Affleck1986:NPB,Affleck1986:LMP,Affleck1987:PRB,Shankar1990:NPB} and subsequent developments concerning
symmetry-protected criticality in quantum spin chains \cite{Oshikawa2017:PRL},
as well as by the scaling theory and proposed critical descriptions
of the integer quantum Hall transition
\cite{Khmelnitskii1983:JETFLett,Pruisken2005:AP,Pruisken2010,Zirnbauer2019:NPB}.
For class AII, the central question is how topologically nontrivial
configurations modify the conductivity flow and how their effects
depend on the discrete topological weight.
Perturbative fluctuations around $Q=\Lambda$ remain in the trivial
sector and therefore do not distinguish $\theta=0$ from $\theta=\pi$,
whereas odd-parity configurations enter the functional integral with
opposite signs in the two theories.
The existence of distinct topological sectors, however, does
not by itself determine their contribution to transport.
We therefore calculate the leading instanton contribution to
determine how it competes with or reinforces weak antilocalization
and thereby modifies the conductivity flow in the two theories.

We summarize the main results in the following subsection.
Readers primarily interested in the RG flow and its physical
consequences may then proceed directly to \cref{sec:RGE-AII}
and consult the detailed derivations in
\cref{sec:top-AII,sec:NonPerturbative-AII} as needed.

\subsection{Main Results}

\begin{figure}
\centering
\includegraphics[width=8.5cm]{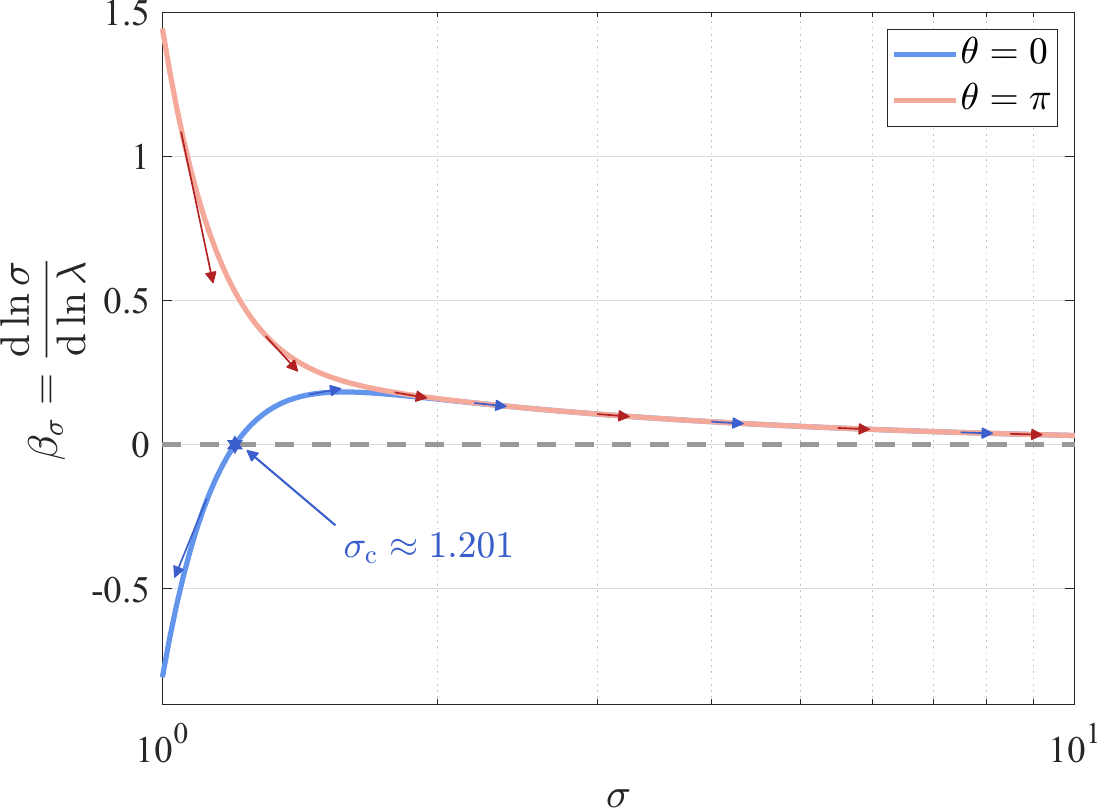}
\caption{RG flow of the dimensionless longitudinal conductivity $\tsg$ for the conventional symplectic class ($\theta=0$) and the topological symplectic class ($\theta=\pi$). The dashed line indicates the unstable fixed point at $\sigma_{\cc}\approx 1.201$ for the conventional symplectic class.}
\label{fig:beta-function}
\end{figure}

Combining the one-loop weak-antilocalization contribution in \cref{eq:Hikami-5-loop} 
with the leading one-instanton correction, we obtain the following RG equation of longitudinal conductivity in the two-dimensional symplectic class:
\begin{equation}
\beta(\tsg,\theta)
\equiv 
\frac{\dd\ln\tsg}{\dd\ln \widetilde{\lambda}}
=
\frac{1}{\pi\tsg}
-\frac{256\ee^{2}}{\pi\tsg}
\ee^{-2\pi\tsg}\cos\theta .
\label{eq:intro-instanton-beta}
\end{equation}
Here, $\tsg(\widetilde{\lambda})$ denotes the running dimensionless longitudinal
conductivity as a function of the scaling parameter $\widetilde{\lambda}$,
while $\theta=0,\pi$ specifies the two allowed topological weights. Notably,
because the discrete topological angle remains unrenormalized at this order,
the present analysis yields a single-parameter flow for $\tsg$, in contrast to
the coupled two-parameter flow of conductivity and a continuously varying
topological angle in the integer quantum Hall problem.
The RG flow of $\tsg$ is shown in \cref{fig:beta-function}.

The second term in \cref{eq:intro-instanton-beta} is nonanalytic in the
inverse conductivity $1/\tsg$ and is therefore inaccessible to any
finite-order perturbative expansion. Its sign directly connects the discrete
topological term to the direction of the nonperturbative contribution, causing
the two theories to exhibit distinct conductivity flows despite sharing the
same perturbative weak-antilocalization correction. 

For the conventional theory with $\theta=0$, the instanton
contribution opposes weak antilocalization. Extrapolating
\cref{eq:intro-instanton-beta} toward conductivities of order
unity yields an unstable fixed point,
\begin{equation}
\sigma_{\cc}
=
\frac{1+4\ln 2}{\pi}
\simeq 1.201 .
\label{eq:intro-instanton-critical-point}
\end{equation}
Within this approximate flow, conductivities above
$\sigma_{\cc}$ increase under coarse graining, whereas those
below $\sigma_{\cc}$ flow toward strong coupling. The unstable fixed
point thus separates metallic and localizing tendencies, 
consistent with numerical evidence for a two-dimensional symplectic
Anderson metal--insulator transition in the Rashba, $\mathrm{SU}(2)$, 
and Ando models. Linearizing the flow around $\sigma_{\cc}$ gives the formal
localization-length exponent
\begin{equation}
\nu = \left[\frac{\partial\beta(\tsg,0)}{\partial\ln\tsg}\right]^{-1}_{\tsg=\sigma_{\cc}}
= \frac{1}{2}.
\label{eq:intro-instanton-critical-exponent}
\end{equation}
This value differs from the numerical estimates quoted above and
should be regarded as a semiclassical estimate obtained by
extrapolating the dilute-instanton expansion beyond its controlled
regime. The calculation nevertheless identifies an explicit
nonperturbative mechanism through which instantons compete with
weak antilocalization in the conventional theory. A quantitative
description of the critical behavior requires further control
of the strong-coupling regime. We discuss this limitation and
its implications in \cref{sec:Discussion}.

For the topological theory with $\theta=\pi$, the instanton
contribution instead reinforces weak antilocalization.
The resulting beta function remains positive and has no
finite-conductivity zero within this approximation.
Consequently, the system flows monotonically toward a
robust metallic phase with nontrivial topology, which may be 
termed a topological symplectic metal. Physically, this regime 
describes the surface states of a three-dimensional strong 
topological insulator, which are protected against Anderson localization.

\section{Topological Structure of the Supersymmetric Nonlinear Sigma Model in Class AII}
\label{sec:top-AII}

The nonperturbative configurations relevant to the conductivity flow are
determined by the topology of the class-AII nonlinear $\sigma$ model
(NL$\sigma$M). We first specify the supermatrix field and its target space in
\cref{subsec:Target-Manifold}, and then describe the geometry and topology of
the compact sector in \cref{subsec:D-C-Sphere}. In
\cref{subsec:Construction-Instanton}, we construct the elementary instanton
solutions within this compact sector. Finally, we show how the resulting symmetry orbits
form an instanton manifold and identify the collective coordinates required for
the semiclassical functional integral in \cref{subsec:Instanton-Manifold}.

\subsection{Target Manifold of the Symplectic NLS\texorpdfstring{$\sigma$}{S}M}
\label{subsec:Target-Manifold}

At zero physical frequency, the diffusive part of the two-dimensional
supersymmetric action is \cite{Efetov1996:SUSY}
\begin{equation}
S_{d}\left[Q\right]=-\frac{\sigma}{16} \Str \left(\nabla Q\right)^{2} +\eta \Str\left(\Lambda Q\right),
\label{eq:action-1}
\end{equation}
where $\sigma$ is the dimensionless bare longitudinal conductivity. The
positive infinitesimal $\eta$ regularizes the functional integral and
selects the retarded-advanced saddle. 
The field $Q$ is an $8\times8$ supermatrix in the product of
retarded-advanced (RA), boson-fermion (BF), and time-reversal (tr)
spaces, subject to $Q^{2}=\Id$.
The reference saddle is
$\Lambda=\sigma^{3}_{\RA}\otimes\Id_{\BF\otimes\tr}$; the Pauli matrices
$\sigma_{i}$ and $\tau_{i}$ act in RA and tr spaces, respectively.

Time-reversal symmetry imposes the additional reality condition
$\overline{Q}=\mathcal{C}_{0}^{\T}Q^{\T}\mathcal{C}_{0}=Q$ \cite{Efetov1996:SUSY}, 
with $\mathcal{C}_{0}=\Lambda C_{0}$ and
\begin{equation}
C_{0}=
\begin{pmatrix}
\ii \tau_{2}&0\\
0&\tau_{1}
\end{pmatrix}_{\BF},
\label{eq:C0}
\end{equation}
where the superscript $\T$ denotes the graded transpose on a complete
supermatrix. A local parametrization satisfying these constraints is
\begin{equation}
Q=T^{-1}\Lambda T,
\label{eq:Q-1}
\end{equation}
with the RA-block representative
\begin{equation}
T=
\begin{pmatrix}
\Id & Z\\
\widetilde{Z} & \Id
\end{pmatrix}_{\RA},
\label{eq:Q-2}
\end{equation}
and $\widetilde{Z}=C_{0}^{\T}Z^{\T}C_{0}$. Each off-diagonal block is a
$4\times4$ supermatrix in BF and tr spaces. \cref{eq:Q-2} is an
unnormalized coordinate representative; the RA-diagonal factors needed
to normalize $T$ commute with $\Lambda$ and can be included on its left
without changing $Q$. The diagonal and off-diagonal tr components of
$Z$ describe diffuson and Cooperon modes, respectively.

Together with the integration contours, the nonlinear and reality
constraints define the target superspace \cite{Zirnbauer1996:JMP}
\begin{equation}
\mathcal{M}_{\rm AII} = \frac{\SpO \left(2,2|4\right)}{\SpO\left(2|2\right)\times\SpO\left(2|2\right)}.
\label{eq:target-manifold-1}
\end{equation}
Its commuting sector contains the noncompact bb factor
\begin{equation}
\mathcal{M}_{\bb} = \frac{\Sp(2,2)}{\Sp(2)\times\Sp(2)},
\label{eq:target-manifold-2}
\end{equation}
and the compact ff factor
\begin{equation}
\mathcal{M}_{\ff} = \frac{\OO(4)}{\OO(2)\times\OO(2)},
\label{eq:target-manifold-3}
\end{equation}
respectively. The noncompact factor is contractible, so the ordinary
homotopy classes of the field configurations are determined by the
compact factor. 
Geometrically, this target manifold is isomorphic to $\mathcal{M}_{\ff}\simeq(S^{2}\times S^{2})/\ZZ_{2}$,
where the $\ZZ_{2}$ quotient identifies pairs of points on the two spheres under simultaneous antipodal inversion.
\cite{Ostrovsky2007:PRL,Ostrovsky2007:EPJS,Altland2023:PRX}.

\subsection{Geometry and Topology of the Compact Sector}
\label{subsec:D-C-Sphere}

For a field approaching a fixed value at infinity, the plane can be
compactified as $\RR^{2}\cup\{\infty\}\cong S^{2}$. Its topological sectors
are therefore characterized by the second homotopy group of the target.
The minimal compact representation and its higher-rank extensions obey \cite{Ostrovsky2007:PRL,Ostrovsky2007:EPJS,Furusaki2007:PRL}
\begin{equation}
\pi_{2}\left[\frac{\OO\left(4n\right)}{\OO\left(2n\right)\times\OO\left(2n\right)}\right]=\begin{cases}
\ZZ\times\ZZ, & n=1,\\
\ZZ_{2}, & n\geqslant2.
\end{cases}
\end{equation}
Here $n$ labels the rank extension of the compact sector. For $n=1$, a
lift to the oriented double cover assigns an integer degree
$N_{1,2}$ to each sphere. The two integer labels provide a finer
classification than the stable $\ZZ_{2}$ invariant retained by the
higher-rank target. The relevant parity is
$N\equiv(N_{1}+N_{2})\mod2$. This map retains only the even or odd sum of
the two degrees and defines a $\ZZ_{2}$ quotient of their integer-valued
homotopy data.

The two spheres can be constructed explicitly within the compact sector.
In what follows, we focus on the $\ff$ sector of the $Z$ field, which is a 
$2\times2$ matrix in tr space satisfying $\widetilde{Z}=-Z^{\dag}=\tau_{1}Z^{\T}\tau_{1}$,
and its allowed components separate into diffuson and Cooperon channels, 
$Z=Z_{\dd}+Z_{\cc}$ \cite{Altland2023:PRX}. A convenient choice of
generators for the diffuson channel is
\begin{equation}
\Gamma_{1}^{\dd}=\sigma_{1}\tau_{0},\qquad
\Gamma_{2}^{\dd}=\sigma_{2}\tau_{3},\qquad
\Gamma_{3}^{\dd}=\sigma_{3}\tau_{3},
\label{eq:diffuson-generators}
\end{equation}
and the corresponding Cooperon generators are
\begin{equation}
 \Gamma_{1}^{\cc}=\sigma_{1}\tau_{2},\qquad
 \Gamma_{2}^{\cc}=-\sigma_{1}\tau_{1},\qquad
 \Gamma_{3}^{\cc}=\sigma_{0}\tau_{3}.
 \label{eq:cooperon-generators}
\end{equation}
They satisfy
$[\Gamma_{i}^{\alpha},\Gamma_{j}^{\alpha}]=2\ii\epsilon_{ijk}\Gamma_{k}^{\alpha}$
for $\alpha=\dd,\cc$, together with
$[\Gamma_{i}^{\dd},\Gamma_{j}^{\cc}]=0$. Thus the compact rotations form two
mutually commuting $\mathfrak{su}(2)$ algebras. In each channel,
$\Gamma_{3}^{\alpha}$ commutes with $\Lambda$ and generates the
$\mathrm{U}(1)$ stabilizer, whereas $\Gamma_{1,2}^{\alpha}$ generate the
two tangent directions. Each orbit is consequently
$\mathrm{SU}(2)/\mathrm{U}(1)\simeq S^{2}$.

Introducing 
$\Gamma_{\pm}^{\alpha}=(\Gamma_{1}^{\alpha}\pm\ii\Gamma_{2}^{\alpha})/2$,
we parametrize a local rotation on either sphere as
\cite{Perelomov1986:GCS}
\begin{equation}
R_{\alpha}(\theta_{\alpha},\phi_{\alpha})=\exp\left[
\frac{\theta_{\alpha}}{2}
\left(
{\ee}^{-\ii\phi_{\alpha}}\Gamma_{+}^{\alpha}
-{\ee}^{{\ii}\phi_{\alpha}}\Gamma_{-}^{\alpha}
\right)\right],
\label{eq:R-1}
\end{equation}
where $\theta_{\alpha}\in[0,\pi]$ and
$\phi_{\alpha}\in[0,2\pi)$ are spatially dependent polar and azimuthal
angles. The rotation acts in the ff sector and is extended by the
identity in the bb sector. The resulting field is
$Q_{\alpha}=R_{\alpha}^{-1}\Lambda R_{\alpha}$.

For configurations restricted to one sphere, the corresponding integer
degree can be written in the supermatrix representation as
\begin{equation}
N_{\dd} = \frac{1}{16\pi{\ii}} \Str\left( \Gamma^{\cc}_{3} Q_{\dd} \nabla_{x} Q_{\dd} \nabla_{y} Q_{\dd} \right)
\label{eq:diffuson-winding}
\end{equation}
in the diffuson channel and
\begin{equation}
N_{\cc} = \frac{1}{16\pi{\ii}} \Str\left( \Gamma^{\dd}_{3} Q_{\cc} \nabla_{x} Q_{\cc} \nabla_{y} Q_{\cc} \right)
\label{eq:cooperon-winding}
\end{equation}
in the Cooperon channel. The insertion in each expression belongs to 
the opposite channel, a distinction essential to the winding-number 
convention. Identifying $(N_{1},N_{2})$ with $(N_{\dd},N_{\cc})$, the
configuration parity becomes
\begin{equation}
N=(N_{\dd}+N_{\cc})\mod 2.
\label{eq:top-1}
\end{equation}

The two class-AII theories are distinguished by the topological angle
$\theta=0$ or $\pi$ modulo $2\pi$. This angle couples to the
configuration parity $N$ through
\cite{Ostrovsky2007:PRL,Ostrovsky2007:EPJS,Altland2023:PRX}
\begin{equation}
S_{\rm top}[Q] = \ii\theta N.
\label{eq:top-2}
\end{equation}
For either allowed value of $\theta$, the full action is
\begin{equation}
S[Q] = S_{d}[Q] + S_{\rm top}[Q].
\label{eq:action-2}
\end{equation}
The corresponding partition function is
\begin{equation}
\mathcal{Z} = \int \DD Q \ee^{-S[Q]}.
\label{eq:partition-function}
\end{equation}
The resulting topological weight, $\ee^{-\ii\theta N}$, equals unity
for the conventional theory with $\theta=0$ and $(-1)^{N}$ for the
nontrivial theory with $\theta=\pi$. The two theories therefore share
the same target space and available instanton configurations, but
assign different relative signs to the even- and odd-parity sectors.

\subsection{Elementary Instantons on the Two Spheres}
\label{subsec:Construction-Instanton}

At $\eta=0$, an elementary instanton is obtained by placing a
texture of unit absolute winding on one compact sphere while leaving the other
sphere and the bb sector at their vacuum values. Its position and size
are described by $\boldsymbol{x}_{0}=(x_{0},y_{0})$ and $\lambda>0$.
Writing $z=x+\ii y$ and $z_{0}=x_{0}+\ii y_{0}$, we introduce the profile functions \cite{Pruisken2005:AP,Tian2016:PRB}
\begin{subequations}
\label{eq:instanton-e-functions}
\begin{align}
e_{0}(\boldsymbol{x})
= & \frac{\lambda}
{\sqrt{|z-z_{0}|^{2}+\lambda^{2}}},
\\
e_{1,s}(\boldsymbol{x})
= &
\frac{(x-x_{0})+{\rm i}s(y-y_{0})}
{\sqrt{|z-z_{0}|^{2}+\lambda^{2}}}.
\end{align}
\end{subequations}
These profiles satisfy the relations
\begin{subequations}
\label{eq:instanton-e-normalization}
\begin{gather}
e_{1}\equiv e_{1,+}
= \frac{z-z_{0}}{\sqrt{|z-z_{0}|^{2}+\lambda^{2}}},
\\
e_{1,-}= e_{1}^{*},
\\
e_{0}^{2}+|e_{1,s}|^{2}= 1.
\end{gather}
\end{subequations}
The label $s=+1$ ($-1$) denotes the instanton (anti-instanton)
orientation. With $\vartheta=\Arg(z-z_{0})$ the spatial azimuth about the
instanton center, a rotation generating either channel is
\begin{equation}
R_{\alpha,s}(\boldsymbol{x}) = \left(\left|e_{1}\right|{\ee}^{-\ii s\vartheta\Gamma_{3}^{\alpha}}
+\ii e_{0}\Gamma_{2}^{\alpha}\right)\otimes\EE_{\ff} + \Id \otimes\EE_{\bb},
\label{eq:instanton-e-rotations}
\end{equation}
Here, $\EE_{\bb}$ and $\EE_{\ff}$ are the BF projectors defined in
\cref{app:Spaces-Labels-Elementary-Operations}.
The identity $e_{0}^{2}+|e_{1,s}|^{2}=1$ ensures the normalization of
this rotation. At infinity, $e_{0}\to0$ and the remaining rotation
commutes with $\Lambda$, so
$\Lambda_{\alpha,s}=R_{\alpha,s}^{-1}\Lambda R_{\alpha,s}$ approaches
$\Lambda$ despite the azimuthal dependence of $R_{\alpha,s}$ itself.
Applying a spatially homogeneous global rotation gives the family
\begin{equation}
Q_{\alpha,s}(\boldsymbol{x}) = T^{-1} \Lambda_{\alpha,s} T,
\label{eq:instanton-Q}
\end{equation}
where $T\in\SpO(2,2|4)$. Unlike the local coordinate matrix in
\cref{eq:Q-2}, $T$ here labels a global orientation of the complete
instanton profile.

These configurations saturate the Bogomol'nyi bound of the gradient
action, giving $S_{d}=2\pi\sigma$. For the nontrivial theory in \cref{eq:top-2}, 
its classical action can therefore be written as
\begin{equation}
S_{\mathrm{cl}}[Q_{\alpha,s}] = 2\pi\sigma-\ii s \theta.
\label{eq:instanton-action}
\end{equation}
Here the subscript $\mathrm{cl}$ denotes the classical action. 
The imaginary action is defined modulo $2\pi\ii$, so the signs $\pm\ii\theta$ give
the same statistical weight. In the conventional theory the imaginary
term is absent, while the classical gradient action remains unchanged.

We can express the transformation relating the two elementary channels in algebraic form. 
The spatially independent transformation
\begin{equation}
U_{\dd\cc} = \begin{pmatrix}
\tau_{0}&0\\
0&\tau_{2}
\end{pmatrix}_{\RA} \otimes\EE_{\ff}
+\Id_{\RA \otimes \tr}\otimes\EE_{\bb}
\label{eq:Udc-full}
\end{equation}
leaves $\Lambda$ invariant and interchanges the generator sets,
$U_{\dd\cc}^{-1}\Gamma_{i}^{\dd}U_{\dd\cc}=\Gamma_{i}^{\cc}$ in the ff
sector. Consequently, the corresponding instanton profiles satisfy
\begin{equation}
Q_{\cc,s}=U_{\dd\cc}^{-1}Q_{\dd,s} U_{\dd\cc}.
\label{eq:Udc-instanton}
\end{equation}
For globally rotated configurations, this relation is understood with
the global orientation conjugated by $U_{\dd\cc}$ as well. Since
$U_{\dd\cc}$ is constant in space and also interchanges the $\Gamma_{3}^{\dd}$ 
and $\Gamma_{3}^{\cc}$ insertions in \cref{eq:diffuson-winding,eq:cooperon-winding}, 
cyclicity of the supertrace gives
\begin{equation}
N_{\cc}\left[
U_{\dd\cc}^{-1}Q_{\dd,s}U_{\dd\cc}
\right]
=N_{\dd}[Q_{\dd,s}].
\label{eq:Udc-winding}
\end{equation}
The transformation exchanges the channel label while preserving the
orientation $s$ and the configuration parity.

\subsection{Structure of the Instanton Manifold}
\label{subsec:Instanton-Manifold}

The collective coordinates consist of translations, dilations, and
global symmetry rotations that change the instanton profile. To
identify the independent global rotations, let
$G\equiv\SpO(2,2|4)$ and quotient by the stabilizer of the entire
spatial configuration \cite{Tian2016:PRB},
\begin{equation}
H \equiv \left\{
h\in G\,\middle|\,
h^{-1}\Lambda_{\alpha,s}(\boldsymbol{x})h
=\Lambda_{\alpha,s}(\boldsymbol{x}),
\ \forall\boldsymbol{x}\in\RR^{2}
\right\}.
\end{equation}
It is important that $H$ fixes the full texture $\Lambda_{\alpha,s}$, rather than only its
asymptotic value $\Lambda$. Because the bb block remains at the vacuum, its
continuous stabilizer is $\Sp(2)\times\Sp(2)$ in the retarded and
advanced sectors. In the compact block, the subgroup preserving the
complete texture is a diagonal $\SO(2)$ acting on the two active
planes. Up to disconnected factors, the stabilizer is thus
\begin{equation}
H = \Sp(2)\times\Sp(2)\times\SO(2),
\label{eq:instanton-stabilizers}
\end{equation}
and the global orbit admits the local factorization
\begin{equation}
\begin{aligned}
G/H \simeq & \left[\frac{\SpO\left(2,2|4\right)}{\SpO\left(2|2\right)\times\SpO\left(2|2\right)}\right]
\\ & 
\times\left[\frac{\SpO\left(2|2\right)}{\Sp\left(2\right)\times\SO\left(2\right)}\right]^{2} \times \SO(2).
\end{aligned}
\label{eq:instanton-manifold-1}
\end{equation}
This factorization organizes the collective coordinates according to
the nested stabilizers $H\subset K\subset G$, where
$K=\SpO(2|2)\times\SpO(2|2)$ fixes the reference vacuum $\Lambda$.

We now describe the hierarchy of symmetry breaking exhibited in \cref{eq:instanton-manifold-1}.
The first factor, $G/K=\mathcal{M}_{\rm AII}$ is the target manifold of the class-AII NLS$\sigma$M
and captures the usual Goldstone modes. The relevant superdimensions are
\begin{subequations}
\begin{align}
\sdim{G} = & (16|16), \\
\sdim{K} = & (8|8), \\
\sdim{(G/K)} = & (8|8).
\end{align}
\end{subequations}
The even part of $G/K$ contains four noncompact bb and four compact ff
directions, and its odd part contains eight Grassmann directions.
The instanton further breaks the eight odd rotations in $K$, giving
the two purely odd factors of superdimension $(0|4)$ in
\cref{eq:instanton-manifold-1}, one for each RA-diagonal sector. Their
even stabilizers commute with the BF grading matrix
$k=\diag_{\BF}\{\Id,-\Id\}$. The remaining even coordinate is the
internal phase of the compact instanton.
Finally, the last factor $\SO(2)$ generates rotations of the internal phase of the instanton.  

Including the complex position $z_{0}$ and the positive scale
$\lambda$, the full zero-frequency instanton manifold is
\begin{equation}
\mathcal{M}_{{\rm I},{\rm full}} = \CC\times\RR_{+}\times (G/H).
\label{eq:instanton-manifold-2}
\end{equation}
Since $\sdim(G/H)=(9|16)$, the two translational coordinates and one
dilation give $\sdim\mathcal{M}_{{\rm I},{\rm full}}=(12|16)$. 

We note that the full $G/H$ orbit is intrinsic to the $\eta=0$ limit,
and the distinction between the full orbit $\mathcal{M}_{{\rm I},{\rm full}}$ 
and the fixed-boundary orbit $\mathcal{M}_{{\rm I},{\rm fixed}}$ is essential 
for the functional integral. At $\eta=0$, the full $G/H$ 
orbit includes global rotations that may change the asymptotic value 
of the field to $T^{-1}\Lambda T$. At finite $\eta$, however, the regulator 
reduces the symmetry from $G$ to $K$ and pins the boundary vacuum 
to $\Lambda$ in the thermodynamic limit.
The boundary-vacuum factor $G/K$ must therefore be separated from
the collective coordinates that preserve this boundary condition.

Geometrically, the projection
\begin{equation}
\pi:G/H\longrightarrow G/K,
\qquad
gH\longmapsto gK,
\end{equation}
records the vacuum orientation at infinity. Imposing
$Q(\infty)=\Lambda$ selects the fiber over the reference vacuum,
$\pi^{-1}(K)=K/H$, and hence
\begin{equation}
\mathcal{M}_{{\rm I},{\rm fixed}}
=\CC\times\RR_{+}\times (K/H),
\label{eq:instanton-manifold-3}
\end{equation}
with $\sdim\mathcal{M}_{{\rm I},{\rm fixed}}=(4|8)$. Thus fixing the
boundary removes the $(8|8)$ vacuum-rotation sector but retains the
position, size, internal phase, and eight odd collective coordinates.

\section{Instanton Contributions to Renormalization in Class AII}
\label{sec:NonPerturbative-AII}

We now evaluate the leading nonperturbative contributions of the instantons constructed in the preceding section to the class-AII NLS$\sigma$M. In the semiclassical regime where $\sigma\gg1$, this requires both the Gaussian fluctuations around each instanton and the integration over its collective coordinates. We first formulate the response to a slowly varying background field and determine the fluctuation spectra in the diffuson and Cooperon instanton backgrounds. The zero modes are identified with tangent directions on the instanton manifold, whose induced metric determines the collective-coordinate measure. The remaining nonzero modes are integrated using Pauli-Villars regularization.

Combining the fluctuation determinant and the collective-coordinate measure yields the one-instanton weight, including its dependence on the conductivity and instanton size. The logarithmic ultraviolet dependence of the fluctuation determinant arising from the non-zero modes reproduces the perturbative weak-antilocalization correction, whereas the instanton contribution introduces an exponentially small correction to the conductivity flow. After accounting for infrared regularization, we evaluate this contribution through the background-field response. The topological angle $\theta$ is found to be nonrenormalized at this order, thereby rendering the coupled flow equations into a single parameter flow of $\sigma$. Remarkably, the sign of the instanton contribution depends on the topological angle: instantons oppose weak antilocalization in the conventional class-AII theory and reinforce it in the topological theory. The resulting flow thus provides a semiclassical description of the critical behavior of the two-dimensional symplectic Anderson transition.

\subsection{Background Field Method and Response Functions}
\label{subsec:BFF}

Motivated by the field theory of integer quantum Hall transition \cite{Pruisken1984_0:NPB,Pruisken1984_1:NPB,Pruisken1984_2:NPB,Pruisken1984_3:NPB,Pruisken1987_1:NPB,Pruisken1987_2:NPB,Pruisken2005:AP,Tian2014:PRL,Tian2016:PRB},
we introduce the background field method to study the renormalization of the field theory of class AII. The background field is introduced through the transformation
\begin{equation}
\mathcal{U}
=\ee^{\ii\left(xj_{1}\Gamma_{1}+yj_{2}\Gamma_{2}\right)}
\otimes\EE_{\ff}
+\Id\otimes\EE_{\bb}.
\label{eq:Kubo-background-field}
\end{equation}
where $\Gamma_{1,2}$ are taken from either of the two sets of
$\mathfrak{su}(2)$ generators in
\cref{eq:diffuson-generators,eq:cooperon-generators}, with the channel
superscript $\alpha$ suppressed, and $j_{1,2}$ are infinitesimal parameters.
Equivalently, the gradients are promoted to covariant derivatives
\begin{equation}
\nabla_{\mu} \to \nabla_{\mu} + \left[\mathcal{U} \nabla_{\mu} \mathcal{U}^{-1}, \bullet \right].
\end{equation}
The response to this background field is characterized by two parameters as follows
\begin{subequations}
\begin{align}
\tsg= & -\frac{1}{2\Omega}\partial^{2}_{j_{1}}\mathcal{Z}\left[\mathcal{U}\right]\Big|_{j_{1,2}\to0,\eta\to0}, \label{eq:Kubo-1a}\\
\ttheta= & \frac{\pi}{{\ii}\Omega}\partial_{j_{1}}\partial_{j_{2}}\mathcal{Z}\left[\mathcal{U}\right]\Big|_{j_{1,2}\to0,\eta\to0}. \label{eq:Kubo-1b}
\end{align}
\end{subequations}
After some straightforward algebra, we obtained the Kubo formula for the two parameters in the framework of the NLS$\sigma$M:
\begin{subequations}
\label{eq:Kubo-2}
\begin{align}
\begin{split}
\tsg&=\frac{\sigma}{8\Omega}
\left\langle
\Str\left(\Gamma_{1}Q\Gamma_{1}Q-\Gamma_{1}^{2}\right)
\right\rangle_{\eta}\\
&\quad+\frac{\sigma^{2}}{32\Omega}
\left\langle
\left\{\Str\left(\Gamma_{1}Q\nabla_{x}Q\right)\right\}^{2}
\right\rangle_{\eta},
\end{split}
\label{eq:Kubo-2a}
\\
\begin{split}
\ttheta&=\theta+\frac{\pi\sigma}{4\Omega}\epsilon_{\mu\nu}
\left\langle
\Str\left(\Gamma_{3}x_{\mu}Q\nabla_{\nu}Q\right)
\right\rangle_{\eta}\\
&\quad+\frac{\ii\pi\sigma^{2}}{16\Omega}
\left\langle
\Str\left(\Gamma_{1}Q\nabla_{x}Q\right)
\Str\left(\Gamma_{2}Q\nabla_{y}Q\right)
\right\rangle_{\eta}.
\end{split}
\label{eq:Kubo-2b}
\end{align}
\end{subequations}
In the above response formulas, $\Gamma_{i}$ is understood as
$\Gamma_{i}\otimes\EE_{\ff}$ acting on the full supermatrix space.
$\Omega$ is the volume of the system, and the functional average of an observable $\mathcal{O}[Q]$ is defined as
\begin{equation}
\langle \mathcal{O}[Q] \rangle_{\eta} \equiv \int \mathcal{D}Q\, \mathcal{O}[Q] \ee^{-S[Q]}.
\end{equation}
In the final calculations, the thermodynamic limit $\Omega\to\infty$ 
is taken prior to the limit $\eta\to 0^{+}$.

\subsection{Gaussian Fluctuations and Their Spectrum}
\label{subsec:gaussian-fluctuation}

In this subsection, we will study the fluctuations around the instanton solution. 
In the semi-classical regime, i.e., the weak coupling limit $\sigma\gg1$, 
the $Q$ functional integral is dominated by the Gaussian fluctuations around the instanton configurations.
For this purpose, we parametrize the $Q$ field as
\begin{equation}
Q=U^{-1} q U.
\label{eq:background-field-decomposition}
\end{equation}
In \cref{eq:background-field-decomposition},
$U\equiv U_{\alpha,s}=R_{\alpha,s}T$, with the channel and orientation
indices $\alpha,s$ suppressed. Here, $T\in\SpO(2,2|4)$ is a global
rotation, and $R_{\alpha,s}$ is given by \cref{eq:instanton-e-rotations}.
The field $q$ describes the fluctuations around the saddle point and
can be parametrized as
\begin{equation}
q = w+\Lambda\sqrt{\Id-w^{2}},
\label{eq:square-root-fast-field}
\end{equation}
and $w$ is a supermatrix with the following structure
\begin{equation}
w=\begin{pmatrix}0 & v\\ -\tilde{v} & 0
\end{pmatrix}_{\RA}, 
\label{eq:w-field-structure}
\end{equation}
The spatial variation is carried by $v$, $\widetilde{v}$, and $R_{\alpha,s}$. Furthermore, 
$v$ and $\widetilde{v}$ are not independent, and they are related by the symmetry constraint
\begin{equation}
\widetilde{v} = C^{\T}_{0} v^{\T} C_{0}.
\label{eq:v-field-symmetry}
\end{equation}

By expanding the action to the second order in $v$ and $\widetilde{v}$, we obtain
\begin{equation}
S\left[ Q \right]\approx S_{\mathrm{cl}} + \delta S_{\np}\left[v,\widetilde{v}\right],
\label{eq:Gaussian-action-expansion}
\end{equation}
where $S_{\mathrm{cl}}$ is the classical action in \cref{eq:instanton-action}, and $\delta S_{\np}$ is the action of the Gaussian fluctuations around the instanton. The latter can be expressed as  
\begin{equation}
\delta S_{\np,\alpha}\left[v,\widetilde{v}\right] = \delta S^{(0)}_{\np,\alpha}+\delta S^{(1)}_{\np,\alpha}+\delta S^{(2)}_{\np,\alpha},
\label{eq:Gaussian-fluctuation-sector-decomposition}
\end{equation}
where
\begin{subequations}
\label{eq:diffuson-Gaussian-actions}
\begin{align}
\delta S^{(0)}_{\np,\dd}= & \frac{\sigma}{8}  \Tr \left[\mu^{2}\left(\mathbf{r}\right) \left(v_{\bb}\widehat{O}^{(0)}\widetilde{v}_{\bb} - v^{\perp}_{\ff}\widehat{O}^{(0)}\widetilde{v}^{\perp}_{\ff}\right) \right] \label{eq:diffuson-Gaussian-action-neutral} \\
\delta S^{(1)}_{\np,\dd}= &\frac{\sigma}{8} \sum_{\rho=\pm}\Tr \Bigg\{ \mu^{2}\left(\mathbf{r}\right) \Big[\left(v_{\fbi}P_{\rho}\right)\widehat{O}^{(1)}_{\rho,s}\left(P_{\rho}\widetilde{v}_{\fb}\right) \notag \\
&\hspace{6em}-\left(P_{\rho}v_{\fb}\right)\widehat{O}^{(1)}_{\rho,s}\left(\widetilde{v}_{\fbi}P_{\rho}\right)\Big] \Bigg\} \label{eq:diffuson-Gaussian-action-charge-one} \\
\delta S^{(2)}_{\np,\dd}= & -\frac{\sigma}{8} \sum_{\rho=\pm}\Tr\left[\mu^{2}\left(\mathbf{r}\right) \left(P_{\rho}v_{\ff}P_{\rho}\right)\widehat{O}^{(2)}_{\rho,s}\left(P_{\rho}\widetilde{v}_{\ff}P_{\rho}\right)\right] \label{eq:diffuson-Gaussian-action-charge-two}
\end{align}
\end{subequations}
for diffuson channels, and 
\begin{subequations}
\label{eq:cooperon-Gaussian-actions}
\begin{align}
\delta S^{(0)}_{\np,\cc}= & \frac{\sigma}{8} \Tr \left[ \mu^{2}\left(\mathbf{r}\right) \left(v_{\bb}\widehat{O}^{(0)}\widetilde{v}_{\bb} - v^{\parallel}_{\ff}\widehat{O}^{(0)}\widetilde{v}^{\parallel}_{\ff}\right) \right] \label{eq:cooperon-Gaussian-action-neutral} \\
\delta S^{(1)}_{\np,\cc}= &\frac{\sigma}{8} \sum_{\rho=\pm}\Tr \Bigg\{ \mu^{2}\left(\mathbf{r}\right) \Big[\left(v_{\fbi}P_{\rho}\right)\widehat{O}^{(1)}_{-\rho,s}\left(P_{\rho}\widetilde{v}_{\fb}\right) \notag \\
&\hspace{6em}-\left(P_{\rho}v_{\fb}\right)\widehat{O}^{(1)}_{\rho,s}\left(\widetilde{v}_{\fbi}P_{\rho}\right)\Big] \Bigg\} \label{eq:cooperon-Gaussian-action-charge-one} \\
\delta S^{(2)}_{\np,\cc}= & -\frac{\sigma}{8} \sum_{\rho=\pm}\Tr\left[\mu^{2}\left(\mathbf{r}\right) \left(P_{\rho}v_{\ff}P_{-\rho}\right)\widehat{O}^{(2)}_{\rho,s}\left(P_{-\rho}\widetilde{v}_{\ff}P_{\rho}\right)\right] \label{eq:cooperon-Gaussian-action-charge-two}
\end{align}
\end{subequations}
for Cooperon channels. In above equations, the projection operators $P_{\pm}$ are defined as
\begin{equation}
P_{\rho} = \frac{\tau_{0}+\rho\tau_{3}}{2}.
\label{eq:tr-Cartan-projectors}
\end{equation}
For $X=v_{\ff}$ or $\widetilde{v}_{\ff}$, we can decompose it into the components parallel and perpendicular to $\tau_{3}$ as $X=X^{\parallel}+X^{\perp}$,
where $\left[\tau_{3},X^{\parallel}\right]=0$ and $\left\{\tau_{3},X^{\perp}\right\}=0$,
respectively. 

In \cref{eq:diffuson-Gaussian-actions,eq:cooperon-Gaussian-actions}, the Gaussian fluctuation operators $\widehat{O}^{(a)}_{\rho,s}$ are defined as \cite{Pruisken1987_1:NPB,Pruisken1987_2:NPB,Pruisken2005:AP,Tian2016:PRB}
\begin{equation}
\widehat{O}^{(a)}_{\rho,s} \equiv -\frac{1}{\mu^{2}\left(\mathbf{r}\right)}
\left( \nabla_{\mu}+ \frac{\ii \rho s a \epsilon_{\mu\nu}r_{\nu}} {r^{2}+\lambda^{2}}
\right)^{2}-\frac{a}{2},
\label{eq:spherical-Hessian-1}
\end{equation}
where $a=0,1,2$, and 
\begin{equation}
\mu\left(\mathbf{r}\right) = \frac{2\lambda}{r^{2}+\lambda^{2}}.
\label{eq:stereographic-conformal-factor}
\end{equation}
$\mathbf{r}=\boldsymbol{x}-\boldsymbol{x}_{0}$ is the relative coordinate with respect to the instanton center $\boldsymbol{x}_{0}$. 
Moreover, despite the fact that the instanton solution are constructed in the diffuson and Cooperon channels separately, the fluctuation fields $v$ and $\widetilde{v}$ carries components in both channels.

To obtain the eigensystem of the operator $\widehat{O}^{(a)}_{\rho,s}$, we first perform a stereographic projection to map the plane to a sphere. The spherical coordinates $\left(\zeta, \vartheta\right)$ are defined as
\begin{equation}
\zeta=\frac{r^{2}-\lambda^{2}}{r^{2}+\lambda^{2}} \in \left[-1, 1\right],  
\label{eq:stereographic-radial-coordinate}
\end{equation}
and 
\begin{equation}
\vartheta = \Arg\left( z-z_{0} \right) \in \left[0, 2\pi\right).
\label{eq:stereographic-azimuthal-coordinate}
\end{equation}
In these coordinates, the operator in \cref{eq:spherical-Hessian-1} 
can be expressed as \cite{Pruisken2005:AP,Tian2016:PRB}
\begin{equation}
\begin{aligned}
\widehat{O}_{\rho,s}^{(a)} =-\Bigg\{
& \frac{\partial}{\partial \zeta}
\left[
(1-\zeta^{2})
\frac{\partial}{\partial \zeta}
\right]
+\frac{1}{1-\zeta^{2}}
\frac{\partial^{2}}{\partial\vartheta^{2}} \\
& -\frac{{\rm i}\rho s a}{1-\zeta}
\frac{\partial}{\partial\vartheta}
-\frac{a^{2}}{4}
\frac{1+\zeta}{1-\zeta}
+\frac{a}{2}
\Bigg\}.
\end{aligned}
\label{eq:spherical-Hessian-2}
\end{equation}

The eigenvalue equations of the operator $\widehat{O}^{(a)}_{\rho,s}$ in 
\cref{eq:spherical-Hessian-2} are 
\begin{equation}
\widehat{O}^{(a)}_{\rho,s} \varPsi^{\left(a;\rho,s\right)}_{J,M} = E^{(a)}_{J} \varPsi^{\left(a;\rho,s\right)}_{J,M} .
\label{eq:spherical-Hessian-3}
\end{equation}
The eigenvalues $E^{(a)}_{J}$ are given by \cite{Pruisken2005:AP,Tian2016:PRB}
\begin{equation}
E^{(a)}_{J} = J(J+a+1), 
\label{eq:spherical-Hessian-eigenvalues}
\end{equation}
where $J=0,1,2,\cdots$, and $-J-a\leqslant M \leqslant J$. 
Moreover, the normalized eigenfunctions $\varPsi^{\left(a;\rho,s\right)}_{J,M}$ 
can be expressed as \cite{Pruisken2005:AP,Tian2016:PRB}
\begin{equation}
\begin{aligned}
\varPsi^{\left(a;\rho,s\right)}_{J,M}(\zeta,\vartheta)
=& \, C_{J,M}^{(a)}
\ee^{-\ii \rho s M\vartheta} (1-\zeta^{2})^{M/2} (1-\zeta)^{a/2}\\
&\times P_{J-M}^{(M+a,M)}(\zeta).
\end{aligned}
\label{eq:normalized-Jacobi-eigenstate}
\end{equation}
Here, $P_{n}^{(\alpha,\beta)}(\zeta)$ is the Jacobi polynomial, 
and $C_{J,M}^{(a)}$ is the normalization constant \cite{Pruisken2005:AP,Tian2016:PRB}
\begin{equation}
C_{J,M}^{(a)} =\frac{1}{2^{M+1}}
\sqrt{\frac{2J+a+1}{2^{a}\pi} \frac{\Gamma(J-M+1)\Gamma(J+M+a+1)}{\Gamma(J+1)\Gamma(J+a+1)} }.
\label{eq:Jacobi-normalization}
\end{equation}
The orthonormality condition is therefore
\begin{equation}
\left\langle \left[\varPsi^{\left(a;\rho,s\right)}_{J,M}\left(\zeta,\vartheta\right)\right]^{*}\varPsi^{\left(a;\rho,s\right)}_{J',M'}\left(\zeta,\vartheta\right)\right\rangle =\delta_{JJ'}\delta_{MM'}.
\label{eq:Jacobi-orthonormality}
\end{equation}
Here, we use the notation $\left\langle \cdots\right\rangle =\int^{1}_{-1}\dd\zeta\int^{2\pi}_{0}\dd\vartheta\left(\cdots\right)$ for brevity.

The functions $\varPsi^{(a;\rho,s)}_{J,M}$ can be identified with monopole
harmonics after introducing $\theta_{\rm I}=2\arctan\frac{\lambda}{r}$ and $\phi_{\mathrm{m}}=\rho s \vartheta$,
and redefining the quantum numbers as $q_{\mathrm{m}}=\frac{a}{2}$, $j=J+q_{\mathrm{m}}$, and $m=M+q_{\mathrm{m}}$.
Since $a=0,1,2$, one has $q_{\mathrm{m}}=0,\frac{1}{2},1$, while $-J-a\leqslant M\leqslant J$ 
becomes the standard range $-j\leqslant m\leqslant j$.
Alternatively, one may write
\begin{equation}
\begin{aligned}
\varPsi^{(a;\rho,s)}_{J,M}
=&(-1)^{m+q_{\mathrm{m}}}
\sqrt{\frac{2j+1}{4\pi}}\,
D^{j}_{m,-q_{\mathrm{m}}}(\phi_{\mathrm{m}},\theta_{\rm I},\phi_{\mathrm{m}}) \\
\equiv &
(-1)^{m+q_{\mathrm{m}}}\,
\mathcal{Y}_{q_{\mathrm{m}}jm}(\theta_{\rm I},\phi_{\mathrm{m}}),
\end{aligned}
\label{eq:monopole-harmonic-identification}
\end{equation}
where the Wigner $D$ functions \cite{Sakurai2020:MQM,Edmonds1957:AMQM,Varshalovich1988:QTAM,Dray1986:JMP} are the matrix elements of an SU(2)
rotation in the angular-momentum basis,
$D^{j}_{m m'}(\alpha,\beta,\gamma)
=\langle jm|
\ee^{-\ii\alpha J_{z}}\ee^{-\ii\beta J_{y}}\ee^{-\ii\gamma J_{z}}
|jm'\rangle$, 
and $\mathcal{Y}_{q_{\mathrm{m}}jm}$ denotes the monopole harmonic \cite{WuYang1976:NPB,WuYang1977:PRD} in the gauge
and phase convention adapted to the present parametrization.

\subsection{Zero Modes and Collective Coordinates}
\label{subsec:zero-mode-bases}

The degeneracy of the eigenvalue $E_{J}^{(a)}$ is given by
\begin{equation}
d^{(a)}_{J} = 2 J + a + 1.
\label{eq:spherical-Hessian-degeneracy}
\end{equation}
At $J=0$, the eigenvalue $E^{(a)}_{0}=0$, and the corresponding eigenfunctions
are the zero modes of the operator $\widehat{O}^{(a)}_{\rho,s}$:
\begin{subequations}
\label{eq:collective-zero-mode-dictionary}
\begin{gather}
\varPsi_{0,0}^{(0)}=\frac{1}{2\sqrt\pi}, \label{eq:zero-mode-0}\\
\varPsi_{0,0}^{(1;\rho,s)}
=\frac{e_{0}}{\sqrt{2\pi}},
\quad
\varPsi_{0,-1}^{(1;\rho,s)}
=\frac{e_{1,\rho s}}{\sqrt{2\pi}}, \label{eq:zero-mode-1}\\
\varPsi_{0,0}^{(2;\rho,s)}
=\sqrt{\frac{3}{4\pi}}\,e_{0}^{2},
\quad
\varPsi_{0,-1}^{(2;\rho,s)}
=\sqrt{\frac{3}{2\pi}}\,e_{0}e_{1,\rho s},
\notag \\
\varPsi_{0,-2}^{(2;\rho,s)}
=\sqrt{\frac{3}{4\pi}}\,e_{1,\rho s}^{2}.  \label{eq:zero-mode-2}
\end{gather}
\end{subequations}
Here $e_{1,\rho s}$ denotes the function in
\cref{eq:instanton-e-functions} with $s$ replaced by $\rho s$.

The component--operator assignment needed for the zero-mode analysis is
summarized in \cref{tab:zero-mode-dictionary}.  For each instanton channel,
the table lists the quadratic pairing, the independent fluctuation
components, and the degeneracy of the associated scalar kernel.
The Pauli parametrization and even-sector integration contours are given in
\cref{eq:v-tr-Pauli-parametrization,eq:v-even-integration-contours}
of \cref{app:fluctuation-action}. The tilde
fields are fixed by \cref{eq:v-field-symmetry} and therefore do not constitute
additional integration variables.  The diffuson and Cooperon blocks describe
alternative instanton backgrounds and should not be combined.  

For either instanton channel, the total operator content of the Gaussian action is
\begin{equation}
4\widehat{O}^{(0)}_{\bb}
\oplus 2\widehat{O}^{(0)}_{\ff,{\rm neutral}}
\oplus 2\widehat{O}^{(2)}_{\ff,{\rm active}}
\mathrel{\big|}8\widehat{O}^{(1)}_{{\rm odd}}.
\label{eq:gaussian-operator-content}
\end{equation}
The subscripts in \cref{eq:gaussian-operator-content} are sector labels rather
than additional indices of the scalar operators, and the vertical bar
separates commuting from Grassmann copies.  
Therefore, the graded zero-mode count is
\begin{equation}
1\times\left(4|0\right) 
+2\times\left(0|8\right)
+3\times\left(2|0\right)
+1\times\left(2|0\right)
=\left(12|16\right).
\label{eq:full-orbit-zero-mode-count}
\end{equation}
This agrees with the superdimension of the full instanton manifold
$\mathcal M_{{\rm I},{\rm full}}=\CC\times\RR_{+}\times G/H$ in
\cref{eq:instanton-manifold-2}.

\begin{table*}
\centering
\begin{tabular}{cccccc}
\toprule 
channel & BF sector & quadratic term & independent components & graded multiplicity & dim  $\ker\widehat{O}^{(a)}$\tabularnewline
\midrule
both & bb & $v_{\bb}\widehat{O}^{(0)}\widetilde{v}_{\bb}$ & $v_{\bb,0},v_{\bb,1},v_{\bb,2},v_{\bb,3}$ & $\left(4|0\right)$ & 1\tabularnewline
\midrule 
\multirow{4}{*}{diffuson} & bf & $\left(v_{\fbi}P_{\rho}\right)\widehat{O}^{(1)}_{\rho,s}\left(P_{\rho}\widetilde{v}_{\fb}\right)$ & $v_{\fbi,0}\pm v_{\fbi,3}$, $v_{\fbi,1}\pm\ii v_{\fbi,2}$ & $\left(0|4\right)$ & 2\tabularnewline
 & fb & $\left(P_{\rho}v_{\fb}\right)\widehat{O}^{(1)}_{\rho,s}\left(\widetilde{v}_{\fbi}P_{\rho}\right)$ & $v_{\fb,0}\pm v_{\fb,3}$, $v_{\fb,1}\pm\ii v_{\fb,2}$ & $\left(0|4\right)$ & 2\tabularnewline
 & ff, active & $\left(P_{\rho}v_{\ff}P_{\rho}\right)\widehat{O}^{(2)}_{\rho,s}\left(P_{\rho}\widetilde{v}_{\ff}P_{\rho}\right)$ & $v_{\ff,0}\pm\ii v_{\ff,3}$ & $\left(2|0\right)$ & 3\tabularnewline
 & ff, neutral & $v^{\perp}_{\ff}\widehat{O}^{(0)}\widetilde{v}^{\perp}_{\ff}$ & $v_{\ff,1}$, $v_{\ff,2}$ & $\left(2|0\right)$ & 1\tabularnewline
\midrule 
\multirow{4}{*}{Cooperon} & bf & $\left(v_{\fbi}P_{\rho}\right)\widehat{O}^{(1)}_{-\rho,s}\left(P_{\rho}\widetilde{v}_{\fb}\right)$ & $v_{\fbi,0}\pm v_{\fbi,3}$, $v_{\fbi,1}\pm\ii v_{\fbi,2}$ & $\left(0|4\right)$ & 2\tabularnewline
 & fb & $\left(P_{\rho}v_{\fb}\right)\widehat{O}^{(1)}_{\rho,s}\left(\widetilde{v}_{\fbi}P_{\rho}\right)$ & $v_{\fb,0}\pm v_{\fb,3}$, $v_{\fb,1}\pm\ii v_{\fb,2}$ & $\left(0|4\right)$ & 2\tabularnewline
 & ff, active & $\left(P_{\rho}v_{\ff}P_{-\rho}\right)\widehat{O}^{(2)}_{\rho,s}\left(P_{-\rho}\widetilde{v}_{\ff}P_{\rho}\right)$ & $v_{\ff,1}\pm\ii v_{\ff,2}$ & $\left(2|0\right)$ & 3\tabularnewline
 & ff, neutral & $v^{\parallel}_{\ff}\widehat{O}^{(0)}\widetilde{v}^{\parallel}_{\ff}$ & $v_{\ff,0}$, $v_{\ff,3}$ & $\left(2|0\right)$ & 1\tabularnewline
\bottomrule
\end{tabular}
\caption{Component--operator dictionary for fluctuations about a single
instanton configuration.  
The penultimate column records the commuting--Grassmann content of 
the independent components coupled to each operator, ordered as
$\left(\text{commuting}|\text{Grassmann}\right)$, while the last column gives
the degeneracy of the corresponding scalar kernel.  The diffuson and
Cooperon blocks represent alternative instanton backgrounds.  The two values
$\rho=\pm$ label constraint-related charge partners and do not provide an
additional multiplicity.}
\label{tab:zero-mode-dictionary}
\end{table*}

Moreover, for the fixed boundary condition $Q(\infty)=\Lambda$,
the admissible kernels are reduced to
\begin{subequations}
\begin{align}
\ker_{Q(\infty)=\Lambda}\widehat O^{(0)}&=\{0\},\\
\ker_{Q(\infty)=\Lambda}\widehat O_{\rho,s}^{(1)}
&=\operatorname{span}\{e_{0}\},\\
\ker_{Q(\infty)=\Lambda}\widehat O_{\rho,s}^{(2)}
&=\operatorname{span}\{e_{0}^{2},e_{0}e_{1,\rho s}\},
\end{align}
\label{eq:fixed-boundary-zero-mode-kernels}
\end{subequations}
since $e_{0}\to0$ whereas $e_{1,\rho s}\to\ee^{\ii\rho s\vartheta}$ at spatial infinity.
Consequently, the fixed-boundary count is
\begin{equation}
1\times\left(0|8\right)+2\times\left(2|0\right)
=\left(4|8\right).
\label{eq:fixed-boundary-zero-mode-count}
\end{equation}
The four commuting modes are the two spatial translations, the scale, and the
compact internal phase, while the eight Grassmann modes are the localized
instanton orientations.   
This agrees with the superdimension of
$\mathcal{M}_{{\rm I},{\rm fixed}}$ in
\cref{eq:instanton-manifold-3}.  The complementary $(8|8)$ modes comprise
four $\bb$ constants, two neutral $\ff$ constants, two active $\ff$ modes
proportional to $e_{1,\rho s}^{2}$, and eight odd modes proportional to
$e_{1,\rho s}$.  They rotate the asymptotic vacuum and span the first factor
$G/K$ of \cref{eq:instanton-manifold-1}; hence they are not integrated as
collective coordinates at fixed boundary.  A finite $\eta$ breaks $G$ to
$K$ and provides the physical pinning that lifts these global, would-be
Goldstone directions. The zero-mode count above refers to the Gaussian fluctuation
operators at $\eta=0$. At finite $\eta$, constrained-instanton corrections can turn some
retained collective coordinates, notably the scale, into quasi-zero modes.

\cref{eq:zero-mode-0,eq:zero-mode-1,eq:zero-mode-2} are essential, since fluctuations along these directions do not cost any action. They are associated with the collective coordinates of the instanton manifold \cite{Mario2015:NPQFT}, and should be treated with caution.

To gain a better understanding of the zero modes, we can consider the infinitesimal motion in the instanton manifold in the basis of the zero modes. For this purpose, we introduce the coordinates of the instanton manifold consisting of $\boldsymbol{l}\equiv\left\{x_{0}, y_{0}, \lambda\right\}$ that distinguish different $R_{\alpha,s}$, and the natural coordinates $\boldsymbol{\xi}$ on $T$. The infinitesimal motion is defined as a displacement $\dd Q$, which is a differential one-form generated by $\dd \boldsymbol{l}$ and $\dd \boldsymbol{\xi}$. Moreover, comparing the displacement $\dd Q$ with the $w$ field in \cref{eq:w-field-structure}, we can identify the one-forms for $v$, $\widetilde{v}$ as follows:
\begin{subequations}
\label{eq:v-field-forms}
\begin{align}
v=&-2\left(U\dd U^{-1}\right)_{+-}, \\
\widetilde{v}=&-2\left(U\dd U^{-1}\right)_{-+}.
\end{align}
\end{subequations}
Here, the indices $\alpha,s$ are suppressed for brevity. The subscripts $+-$ and
$-+$ specify the RA blocks.

To proceed, we first introduce $\kt=T\dd T^{-1}$, which takes values in the Lie algebra of $\SpO(2,2|4)$ and thus satisfies $\overline{\kt}=-\kt$. The Maurer--Cartan form in the local instanton frame, defined by $\Theta_{\alpha,s}\equiv U_{\alpha,s}\dd U_{\alpha,s}^{-1}$, can be expressed as
\begin{equation}
\Theta_{\alpha,s}
=R_{\alpha,s}\kt R_{\alpha,s}^{-1}
+R_{\alpha,s}\dd R_{\alpha,s}^{-1}.
\label{eq:zero-mode-collective-connection}
\end{equation}
This expression can be simplified by noting that $R_{\alpha,s}$ acts as the identity in the $\bb$ sector. Throughout the calculation, we adopt the convention that the exterior differential $\dd$ is even, so that each coordinate one-form has the same Grassmann parity as its corresponding collective coordinate.

For the diffuson instanton, the bb blocks of $v$, $\widetilde{v}$ are proportional to the neutral zero mode,
\begin{subequations}
\label{eq:zero-mode-diffuson-bb-one-forms}
\begin{align}
v_{\bb,\dd,s}
&=-4\sqrt{\pi}\varPsi_{0,0}^{(0)} \kt_{\bb}^{+-},\\
\widetilde v_{\bb,\dd,s}
&=-4\sqrt{\pi}\varPsi_{0,0}^{(0)}\kt_{\bb}^{-+}.
\end{align}
\end{subequations}
The odd blocks decompose into the charge-one bases as
\begin{subequations}
\label{eq:zero-mode-diffuson-odd-one-forms}
\begin{align}
v_{\fbi,\dd,s}P_{\rho}
=&2\sqrt{2\pi}\left[\rho\varPsi_{0,0}^{(1;-\rho,s)}\kt_{\fbi}^{++}
-\varPsi_{0,-1}^{(1;-\rho,s)}\kt_{\fbi}^{+-} \right]P_{\rho},\\
\widetilde v_{\fbi,\dd,s}P_{\rho}
=&-2\sqrt{2\pi}\left[\varPsi_{0,-1}^{(1;\rho,s)} \kt_{\fbi}^{-+}
+\rho\varPsi_{0,0}^{(1;\rho,s)}\kt_{\fbi}^{--} \right]P_{\rho},\\
P_{\rho} v_{\fb,\dd,s} 
=&-2\sqrt{2\pi}P_{\rho}\left[\varPsi_{0,-1}^{(1;-\rho,s)}\kt_{\fb}^{+-} 
+\rho \varPsi_{0,0}^{(1;-\rho,s)}  \kt_{\fb}^{--}\right],\\
P_{\rho} \widetilde v_{\fb,\dd,s}
=&2\sqrt{2\pi}P_{\rho}\left[\rho\varPsi_{0,0}^{(1;\rho,s)}\kt_{\fb}^{++}
-\varPsi_{0,-1}^{(1;\rho,s)}\kt_{\fb}^{-+}\right].
\end{align}
\end{subequations}
Here and below the charge label attached to $\varPsi_{0,0}^{(1;\rho,s)}\propto e_{0}$ 
only records the operator sector, as the function itself is independent of $\rho$ and $s$.

For the ff block, the Lie-algebra constraint ($\overline{\kt}=-\kt$) yields directly
\begin{subequations}
\label{eq:zero-mode-ff-Maurer-Cartan-reality}
\begin{align}
\kt^{\pm\pm}_{\ff} = & - \tau_{1} \left(\kt^{\pm\pm}_{\ff}\right)^{\T} \tau_{1}, \\
\kt^{-+}_{\ff} = & \tau_{1} \left(\kt^{+-}_{\ff}\right)^{\T} \tau_{1}.
\end{align}
\end{subequations}
In particular, $\kt^{++}_{\ff}=\kt^{++}_{\ff,3}\tau_{3}$ and
$\kt^{--}_{\ff}=\kt^{--}_{\ff,3}\tau_{3}$.  
Introducing the shorthand $\dd z_{0,\rho s}=\dd x_{0}+\ii\rho s\dd y_{0}$,
the active diffuson components then take the form
\begin{subequations}
\label{eq:zero-mode-diffuson-active-ff-one-forms}
\begin{equation}
\begin{split}
P_{\rho} v_{\ff,\dd,s} P_{\rho}
={}&4\sqrt{\frac{\pi}{3}}\Bigg[
\left(
\kt^{-+}_{\ff,\rho\rho}
+\rho\frac{\dd z_{0,-\rho s}}{\lambda}
\right)
\varPsi_{0,0}^{(2;-\rho,s)}
\\
&+\frac{1}{\sqrt{2}}
\left(
\kt^{++}_{\ff,3}-\kt^{--}_{\ff,3}
+\rho\frac{\dd\lambda}{\lambda}
\right)
\varPsi_{0,-1}^{(2;-\rho,s)}
\\
&-\kt^{+-}_{\ff,\rho\rho}
\varPsi_{0,-2}^{(2;-\rho,s)}
\Bigg]P_{\rho},
\end{split}
\end{equation}
\begin{equation}
\begin{split}
P_{\rho}\widetilde v_{\ff,\dd,s}P_{\rho}
={}&4\sqrt{\frac{\pi}{3}}\Bigg[
\left(
\kt^{+-}_{\ff,\rho\rho}
-\rho\frac{\dd z_{0,\rho s}}{\lambda}
\right)
\varPsi_{0,0}^{(2;\rho,s)}
\\
&+\frac{1}{\sqrt{2}}
\left(
\kt^{++}_{\ff,3}-\kt^{--}_{\ff,3}
-\rho\frac{\dd\lambda}{\lambda}
\right)
\varPsi_{0,-1}^{(2;\rho,s)}
\\
&-\kt^{-+}_{\ff,\rho\rho}
\varPsi_{0,-2}^{(2;\rho,s)}
\Bigg]P_{\rho}.
\end{split}
\end{equation}
\end{subequations}
The perpendicular ff components are neutral and reduce to the constant
zero mode,
\begin{subequations}
\label{eq:zero-mode-diffuson-neutral-ff-one-forms}
\begin{align}
P_{\rho}v_{\ff,\dd,s}P_{-\rho}
&=-4\sqrt{\pi}\,\kt^{+-}_{\ff,\rho,-\rho}
\varPsi_{0,0}^{(0)}|\rho\rangle\langle-\rho|,\\
P_{-\rho}\widetilde v_{\ff,\dd,s}P_{\rho}
&=-4\sqrt{\pi}\,\kt^{-+}_{\ff,-\rho,\rho}
\varPsi_{0,0}^{(0)}|-\rho\rangle\langle\rho|.
\end{align}
\end{subequations}
This projector ordering displays the two factors that are paired by the tr
trace.  The equality
$\kt^{-+}_{\ff,-\rho,\rho}=\kt^{+-}_{\ff,-\rho,\rho}$ follows directly
from \cref{eq:zero-mode-ff-Maurer-Cartan-reality}.
Furthermore, the parallel and perpendicular components of 
$v_{\ff,\dd,s}$ can be expressed as
\begin{subequations}
\label{eq:zero-mode-diffuson-ff-parallel-perpendicular}
\begin{align}
v_{\ff,\dd,s}^{\parallel}=&\sum_{\rho=\pm}P_{\rho}v_{\ff,\dd,s}P_{\rho},
\\
v_{\ff,\dd,s}^{\perp}=&\sum_{\rho=\pm}P_{\rho}v_{\ff,\dd,s}P_{-\rho},
\end{align}
\end{subequations}
respectively, with a similar decomposition for $\widetilde v_{\ff,\dd,s}$.

The Cooperon expressions can be written compactly using the exact channel
rotation $U_{\dd\cc}$ in \cref{eq:Udc-full}.  Under the corresponding
conjugation $\kt\mapsto U_{\dd\cc}^{-1}\kt U_{\dd\cc}$, one finds
\begin{equation}
\begin{array}{c|cc}
&v_{\cc,s}&\widetilde v_{\cc,s}\\ \hline
\bb&v_{\bb,\dd,s}&\widetilde v_{\bb,\dd,s}\\
\fbi&v_{\fbi,\dd,s}\tau_{2}&\widetilde v_{\fbi,\dd,s}\\
\fb&v_{\fb,\dd,s}&\tau_{2}\widetilde v_{\fb,\dd,s}\\
\ff&v_{\ff,\dd,s}\tau_{2}&\tau_{2}\widetilde v_{\ff,\dd,s}
\end{array}
\label{eq:zero-mode-channel-one-form-map}
\end{equation}
where the diffuson expressions on the right-hand side are evaluated at the
mapped Maurer--Cartan form.  Equivalently, the Cooperon odd blocks are
\begin{subequations}
\label{eq:zero-mode-cooperon-odd-one-forms}
\begin{align}
v_{\fbi,\cc,s}P_{\rho}
=&-2\sqrt{2\pi}\left[
\ii\varPsi_{0,0}^{(1;\rho,s)}\kt_{\fbi}^{++}\tau_{1}
+\varPsi_{0,-1}^{(1;\rho,s)}\kt_{\fbi}^{+-}
\right]P_{\rho},\\
\widetilde v_{\fbi,\cc,s}P_{\rho}
=&-2\sqrt{2\pi}\left[
\varPsi_{0,-1}^{(1;\rho,s)}\kt_{\fbi}^{-+}
+\ii\varPsi_{0,0}^{(1;\rho,s)}\kt_{\fbi}^{--}\tau_{1}
\right]P_{\rho},\\
P_{\rho}v_{\fb,\cc,s}
=&-2\sqrt{2\pi}P_{\rho}\left[
\varPsi_{0,-1}^{(1;-\rho,s)}\kt_{\fb}^{+-}
-\ii\varPsi_{0,0}^{(1;-\rho,s)}\tau_{1}\kt_{\fb}^{--}
\right],\\
P_{\rho}\widetilde v_{\fb,\cc,s}
=&2\sqrt{2\pi}P_{\rho}\left[
\ii\varPsi_{0,0}^{(1;-\rho,s)}\tau_{1}\kt_{\fb}^{++}
-\varPsi_{0,-1}^{(1;-\rho,s)}\kt_{\fb}^{-+}
\right].
\end{align}
\end{subequations}
The active Cooperon components follow from the diagonal diffuson components
in \cref{eq:zero-mode-diffuson-active-ff-one-forms} without introducing
additional coefficient functions:
\begin{equation}
\begin{aligned}
P_{\rho}v_{\ff,\cc,s}P_{-\rho}
&=\left(P_{\rho}v_{\ff,\dd,s}P_{\rho}\right)\tau_{2}P_{-\rho},\\
P_{-\rho}\widetilde v_{\ff,\cc,s}P_{\rho}
&=P_{-\rho}\tau_{2}
\left(P_{\rho}\widetilde v_{\ff,\dd,s}P_{\rho}\right).
\end{aligned}
\label{eq:zero-mode-cooperon-active-ff-one-forms}
\end{equation}
The neutral Cooperon components are
\begin{equation}
v_{\ff,\cc,s}^{\parallel}
=v_{\ff,\dd,s}^{\perp}\tau_{2},
\qquad
\widetilde v_{\ff,\cc,s}^{\parallel}
=\tau_{2}\widetilde v_{\ff,\dd,s}^{\perp},
\label{eq:zero-mode-cooperon-neutral-ff-one-forms}
\end{equation}
and remain proportional to $\varPsi_{0,0}^{(0)}$.  Hence every term above
belongs to the kernel assigned to its BF and tr component in
\cref{tab:zero-mode-dictionary}; the relations
\cref{eq:v-field-symmetry} pair the two charge sectors without
introducing additional collective-coordinate one-forms.

\subsection{Functional Measure on the Instanton Manifold}

For the functional average of a quantity $\mathcal{O}$ in \cref{eq:Kubo-2a,eq:Kubo-2b}, the non-perturbative contribution has the following form
\begin{equation}\begin{aligned}
\mathcal{O}_{\np} \equiv \sum_{\alpha,s} & \int \DD Q_{\alpha,s} \, \mathcal{O}\left[Q_{\alpha,s}\right] \ee^{- \eta \Str\left(\Lambda Q_{\alpha,s}\right)}\\
& \times \int \DD\left[v',\widetilde{v}' \right] \ee^{-S_{\mathrm{cl}} - \delta S_{\np}\left[v',\widetilde{v}' \right] }.
\label{eq:non-perturbative-functional-average}
\end{aligned}\end{equation}
Here, in \cref{eq:non-perturbative-functional-average}, the functional integral is factorized into two parts. The first integral is over the instanton manifold generated 
by the zero modes, which will be the central issue in the following discussion. The second integral is over the fluctuation fields $v'$, $\widetilde{v}'$ spanned by the non-zero modes, which will be treated in the next subsection \cref{subsec:fluctuation-determinant}.

The main task of this subsection is to derive the functional measure on the instanton manifold. For this purpose, we first introduce the line element on the instanton manifold, which is defined as $\dd s^{2} \equiv -\frac{1}{16}\left\langle\str\left(\dd Q \right)^{2}\right\rangle$ \cite{Efetov1996:SUSY,Mirlin1994:AP,Tian2016:PRB}, where $\dd Q$ is the differential one-form on the instanton manifold as discussed in \cref{subsec:zero-mode-bases}. Then, we can express the line element in terms of the one-forms $v$, $\widetilde{v}$ in \cref{eq:v-field-forms}, and we obtain
\begin{equation}
\dd s^{2} = \frac{1}{8}\left\langle\str\left(\widetilde{v}v\right)\right\rangle.
\label{eq:line-element-1}
\end{equation}

Substituting \cref{eq:zero-mode-diffuson-bb-one-forms,eq:zero-mode-diffuson-odd-one-forms,eq:zero-mode-diffuson-active-ff-one-forms,eq:zero-mode-diffuson-neutral-ff-one-forms} into \cref{eq:line-element-1} yields
\begin{equation}
\dd s^{2}= \dd s^{2}_{0}+\dd s^{2}_{1}+\dd s^{2}_{2}
\label{eq:line-element-2}
\end{equation}
with
\begin{subequations}
\label{eq:line-element-3}
\begin{align}
\dd s^{2}_{0}\equiv & \left\langle e^{2}_{0}|e_{1}|^{2}\right\rangle \left[\left(\frac{\dd\lambda}{\lambda}\right)^{2}+\left(\dd\phi\right)^{2}\right]+\left\langle e^{4}_{0}\right\rangle \frac{\dd z_{0}\dd z^{*}_{0}}{\lambda^{2}}, \label{eq:line-element-3-0} \\
\dd s^{2}_{1}\equiv & \frac{\left\langle e^{2}_{0}\right\rangle }{2}\tr\left(\kt^{--}_{\fbi}\kt^{--}_{\fb}-\kt^{++}_{\fb}\kt^{++}_{\fbi}\right), \label{eq:line-element-3-1}\\
\dd s^{2}_{2}\equiv & -\frac{\left\langle |e_{1}|^{4}\right\rangle }{2}\sum_{\rho=\pm}\kt^{+-}_{\ff,\rho\rho}\kt^{-+}_{\ff,\rho\rho} +\frac{\left\langle 1\right\rangle }{2}\tr\left(\kt^{-+}_{\bb}\kt^{+-}_{\bb}-\kt^{-+,\perp}_{\ff}\kt^{+-,\perp}_{\ff}\right) \notag \\
& +\frac{\left\langle |e_{1}|^{2}\right\rangle }{2}\tr\left(\kt^{-+}_{\fbi}\kt^{+-}_{\fb}-\kt^{-+}_{\fb}\kt^{+-}_{\fbi}\right), \label{eq:line-element-3-2}
\end{align}
\end{subequations}
where we have eliminated the mixing between the translational and
parallel ff one-forms by the following triangular linear redefinition
of the differential one-forms:
\begin{equation}
\frac{\dd z_{0,-\rho s}}{\lambda}+\rho\kt^{-+}_{\ff,\rho\rho}\to\frac{\dd z_{0,-\rho s}}{\lambda},\,
\frac{\dd z_{0,\rho s}}{\lambda}-\rho\kt^{+-}_{\ff,\rho\rho}\to\frac{\dd z_{0,\rho s}}{\lambda},
\end{equation}
For the internal phase-shift parameter $\phi$, we introduce the real
one-form $\dd\phi$ through
\begin{equation}
\ii\dd\phi \equiv \kt^{++}_{\ff,3}-\kt^{--}_{\ff,3}.
\end{equation}

\cref{eq:line-element-2,eq:line-element-3-0,eq:line-element-3-1,eq:line-element-3-2} indicate a factorizable structure of the functional measure on the instanton manifold. 
Particularly, the first term $\dd s^{2}_{0}$ in \cref{eq:line-element-3-0} is associated with the instanton coordinates $\left\{x_{0},y_{0}\right\}$, size $\lambda$, and internal phase-shift parameter $\phi$, which are disentangled from other generators $\kt$.
It induces a measure
\begin{equation}
\dd \Omega_{0} = \frac{\left\langle e^{2}_{0}|e_{1}|^{2}\right\rangle \left\langle e^{4}_{0}\right\rangle}{\pi^{2}} \frac{\dd \lambda}{\lambda^{3}} \dd^{2} \boldsymbol{x}_{0} \dd \phi,
\label{eq:instanton-translation-scale-phase-measure}
\end{equation}
Here, $\dd^{2} \boldsymbol{x}_{0}\equiv\dd x_{0}\,\dd y_{0}$ is the two-dimensional instanton-center measure. We adopt the convention that the measure of a commuting variable is normalized by a factor of $\pi^{-1/2}$.

For a global rotation $T\in G$, we can factorize it into $T=T_{0}T_{1}$, where
$T_{0} = h u_{0} u$, with $h\in H$, 
\begin{equation}
u_{0} \in \SO(2),
\end{equation}
\begin{equation}
u \in \left[\frac{\SpO(2|2)}{\Sp(2)\times\SO(2)}\right]^{2},
\end{equation}
and $T_{1}\in G/K$.
The rotation $u_{0}\left(\phi\right)$ implements the internal phase shift of the instanton, 
and can be parametrized as
\begin{equation}
u_{0}\left(\phi\right) = \ee^{-\ii\frac{\phi}{2}\Gamma^{\alpha}_{3}} \otimes \EE_{\ff} + \Id \otimes \EE_{\bb}.
\end{equation}
Moreover, the two purely odd coset factors correspond to the retarded and
advanced sectors. Their representatives $u_{1}$ and $u_{2}$,
respectively, enter the block-diagonal rotation
\begin{equation}
u = \begin{pmatrix}
u_{1} & 0 \\
0 & u_{2}
\end{pmatrix}_{\RA}.
\end{equation}
We use the exact polynomial parametrization
\begin{subequations}
\label{eq:odd-polynomial-representative}
\begin{align}
u_{1}&=
\begin{pmatrix}
\Id+\frac{1}{2}\upsilon\upsilon^{\dagger}
+\frac{3}{8}\left(\upsilon\upsilon^{\dagger}\right)^{2}&
\upsilon+\frac{1}{2}\upsilon\upsilon^{\dagger}\upsilon\\
\upsilon^{\dagger}+\frac{1}{2}\upsilon^{\dagger}\upsilon\upsilon^{\dagger}&
\Id+\frac{1}{2}\upsilon^{\dagger}\upsilon
+\frac{3}{8}\left(\upsilon^{\dagger}\upsilon\right)^{2}
\end{pmatrix}_{\BF}, \\
u_{2}&=
\begin{pmatrix}
\Id+\frac{1}{2}\kappa^{\dagger}\kappa
+\frac{3}{8}\left(\kappa^{\dagger}\kappa\right)^{2}&
\ii\left(\kappa^{\dagger}
+\frac{1}{2}\kappa^{\dagger}\kappa\kappa^{\dagger}\right)\\
-\ii\left(\kappa
+\frac{1}{2}\kappa\kappa^{\dagger}\kappa\right)&
\Id+\frac{1}{2}\kappa\kappa^{\dagger}
+\frac{3}{8}\left(\kappa\kappa^{\dagger}\right)^{2}
\end{pmatrix}_{\BF}.
\end{align}
\end{subequations}
Here $\upsilon$ and $\kappa$ are $2\times2$ Grassmann matrices
acting in $\tr$ space. The retarded-sector matrix and its adjoint
have the component structure
\begin{equation}
\upsilon=
\begin{pmatrix}
\upsilon_{1}&\upsilon_{2}^{*}\\
\upsilon_{2}&-\upsilon_{1}^{*}
\end{pmatrix}_{\tr},
\qquad
\upsilon^{\dagger}=
\begin{pmatrix}
\upsilon_{1}^{*}&\upsilon_{2}^{*}\\
-\upsilon_{2}&\upsilon_{1}
\end{pmatrix}_{\tr}.
\label{eq:retarded-odd-coordinates}
\end{equation}
Their advanced-sector counterparts are
\begin{equation}
\kappa=
\begin{pmatrix}
\kappa_{1}&\kappa_{2}\\
\kappa_{2}^{*}&-\kappa_{1}^{*}
\end{pmatrix}_{\tr},
\qquad
\kappa^{\dagger}=
\begin{pmatrix}
\kappa_{1}^{*}&-\kappa_{2}\\
\kappa_{2}^{*}&\kappa_{1}
\end{pmatrix}_{\tr}.
\label{eq:advanced-odd-coordinates}
\end{equation}
The polynomial expansions in
\cref{eq:odd-polynomial-representative} terminate exactly at
fourth order because each sector contains four independent
Grassmann generators. A detailed derivation of these
representatives and a discussion of their symmetry and reality
properties are provided in \cref{subsec:odd-coset-construction}.

We next evaluate the RA-diagonal Maurer--Cartan components entering
\cref{eq:line-element-3-1}.  Since the boundary condition fixes the first
factor $G/K$ of the instanton manifold, we set $T_{1}=\Id$ and write
$T=h u_{0}u$.  The factor $h\in H$ is a choice of representative rather
than a collective coordinate, as we have $h^{-1}\Lambda_{\alpha,s}h=\Lambda_{\alpha,s}$ by the definition of the stabilizer.
Nevertheless, it is useful to retain $h$ temporarily in order to verify
that the induced line element is independent of the chosen representative.
From $\kt=T\dd T^{-1}$ one obtains
\begin{equation}
\kt=h\left[u_{0}\left(u\dd u^{-1}\right)u_{0}^{-1}
+u_{0}\dd u_{0}^{-1}\right]h^{-1}+h\dd h^{-1}.
\label{eq:fixed-boundary-Maurer-Cartan-decomposition}
\end{equation}
Both $u_{0}\dd u_{0}^{-1}$ and $h\dd h^{-1}$ are diagonal in BF space.
They therefore do not contribute to the BF and FB blocks in
\cref{eq:line-element-3-1}.

Consequently, we obtained the line element on the purely odd factors as
\begin{equation}
\begin{aligned}
\dd s_{1}^{2}
=\frac{\left\langle e_{0}^{2}\right\rangle}{2}\Bigg\{&
\tr\left[
\left(\Id-\kappa^{\dagger}\kappa\right)^{-1}
\dd\kappa^{\dagger}
\left(\Id-\kappa\kappa^{\dagger}\right)^{-1}
\dd\kappa
\right]\\
&-\tr\left[
\left(\Id-\upsilon^{\dagger}\upsilon\right)^{-1}
\dd\upsilon^{\dagger}
\left(\Id-\upsilon\upsilon^{\dagger}\right)^{-1}
\dd\upsilon
\right]\Bigg\}.
\end{aligned}
\label{eq:odd-coset-line-element-1}
\end{equation}
Thus the stabilizer does not disappear from each Maurer--Cartan block
separately, but it drops out of the invariant line element, as required for
a metric on the quotient.

It remains to determine the oriented Berezin measure induced by
\cref{eq:odd-coset-line-element-1}. To this end, we order the Grassmann
coordinates as
\begin{subequations}
\label{eq:odd-coordinate-ordering}
\begin{align}
\psi_{\upsilon} = & \left(\upsilon_{1},\upsilon_{2}^{*},
\upsilon_{1}^{*},\upsilon_{2}\right)^{\T},\\
\psi_{\kappa}   = & \left(\kappa_{1}^{*},\kappa_{2},
\kappa_{1},\kappa_{2}^{*}\right)^{\T},
\end{align}
\end{subequations}
so that the metric tensor becomes block off-diagonal. 
Correspondingly, \cref{eq:odd-coset-line-element-1} simplifies to
\begin{equation}
\dd s^{2}_{1}=\dd\psi^{{\rm T}}_{\upsilon}G_{\upsilon}\dd\psi_{\upsilon}+\dd\psi^{{\rm T}}_{\kappa}G_{\kappa}\dd\psi_{\kappa},
\label{eq:odd-coset-line-element-2}
\end{equation}
where $G_{\upsilon,\kappa}=\frac{\left\langle e^{2}_{0}\right\rangle }{2}\left(\begin{array}{cc}
 & g_{\upsilon,\kappa}\\
-g^{{\rm T}}_{\upsilon,\kappa}
\end{array}\right)$,
and the explicit $2\times2$ blocks are
\begin{subequations}
\label{eq:odd-coset-line-element-3}
\begin{align}
g_{\upsilon}
&=\begin{pmatrix}
1-2\upsilon_{1}\upsilon_{1}^{*}\upsilon_{2}\upsilon_{2}^{*}
&-2\upsilon_{1}^{*}\upsilon_{2}^{*}\\
2\upsilon_{1}\upsilon_{2}
&-1+2\upsilon_{1}\upsilon_{1}^{*}\upsilon_{2}\upsilon_{2}^{*}
\end{pmatrix},
\label{eq:explicit-odd-block-upsilon}\\
g_{\kappa}
&=\begin{pmatrix}
1-2\kappa_{1}^{*}\kappa_{1}\kappa_{2}^{*}\kappa_{2}
&-2\kappa_{1}\kappa_{2}\\
2\kappa_{1}^{*}\kappa_{2}^{*}
&-1+2\kappa_{1}^{*}\kappa_{1}\kappa_{2}^{*}\kappa_{2}
\end{pmatrix}.
\label{eq:explicit-odd-block-kappa}
\end{align}
\end{subequations}
The Pfaffians of the $4\times4$
antisymmetric matrices $G_{\upsilon}$ and $G_{\kappa}$ then follow directly
from the determinants of the corresponding $2\times2$ off-diagonal blocks:
\begin{equation}
\mathrm{Pf}G_{\upsilon,\kappa} = -\left(\frac{\left\langle e_{0}^{2}\right\rangle}{2}\right)^{2} \det g_{\upsilon,\kappa}.
\end{equation}
Because the entries of $g_{\upsilon}$ and $g_{\kappa}$ are 
Grassmann-even, their ordinary determinants are well defined 
and evaluate to $\det g_{\upsilon} = \det g_{\kappa} = -1$. 

The two sectors do not mix in \cref{eq:odd-coset-line-element-2}, so the eight-dimensional odd metric is $G_{\mathrm{odd}}=\diag\left(G_{\upsilon},G_{\kappa}\right)$. 
Accordingly, the induced geometric measure is
\begin{equation}
\dd\Omega_{1}
=\left(\frac{2}{\left\langle e_{0}^{2}\right\rangle}\right)^{4} \dd \Xi,
\label{eq:odd-coset-induced-measure}
\end{equation}
where 
\begin{equation}
\dd \Xi \equiv \dd\upsilon_{1}\dd\upsilon_{1}^{*}
\dd\upsilon_{2}\dd\upsilon_{2}^{*}
\dd\kappa_{1}^{*}\dd\kappa_{1}
\dd\kappa_{2}^{*}\dd\kappa_{2}
\end{equation}
is the dimensionless Berezin measure on the odd coset. 

We finally restore the boundary-vacuum orbit $T_{1}\in G/K$.  
An explicit coordinate chart on $G/K$ is not required to extract the
profile-dependent factor in its measure.  Indeed, the BB sector contains
four real commuting directions with metric coefficient $\left\langle1\right\rangle$;
the neutral and active FF sectors contain two real commuting directions
with metric coefficients $\left\langle1\right\rangle$ and
$\left\langle|e_{1}|^{4}\right\rangle$, respectively; and the odd sector
contains eight real Grassmann directions, or four Grassmann pairs, with
metric coefficient $\left\langle|e_{1}|^{2}\right\rangle$.  Therefore, the commuting
directions contribute the square root of their determinant, whereas the
Grassmann directions contribute the inverse square root.  Following the
factor extraction used for the boundary orbit in
Ref.~\cite{Tian2016:PRB}, we obtain
\begin{equation}
\begin{aligned}
\dd\Omega_{2}
&=\frac{\left\langle1\right\rangle^{3}
\left\langle|e_{1}|^{4}\right\rangle}
{\left\langle|e_{1}|^{2}\right\rangle^{4}}
\dd\Omega_{G/K}\\
\end{aligned}
\label{eq:boundary-orbit-induced-measure}
\end{equation}
Here $\dd\Omega_{G/K}$ denotes the dimensionless invariant reference
measure with the compact and noncompact contours, orientation, and
coordinate normalization held fixed.  
A finite $\eta$ regulates and
localizes the ensuing $G/K$ integral near the vacuum, but does not alter
this metric prefactor.

Combining the three mutually orthogonal contributions to the line element,
the complete measure on the full instanton manifold for a fixed channel
$\alpha$ and orientation $s$ is
\begin{equation}
\begin{aligned}
\DD Q_{\alpha,s}
=&\dd\Omega_{0}\,\dd\Omega_{1}\,\dd\Omega_{2}\\
=&\frac{128}{27\pi^{4}} \frac{\dd\lambda}{\lambda^{3}} \dd^{2} \boldsymbol{x}_{0} \dd\phi \,
\dd \Xi \,\dd\Omega_{G/K}.
\end{aligned}
\label{eq:full-instanton-induced-measure}
\end{equation}
The prefactor is independent of both $\alpha$ and $s$, since the
diffuson--Cooperon map preserves the supertrace and reversing $s$ merely
conjugates the charged profiles.  

\subsection{Fluctuation Determinant and Weak Antilocalization}
\label{subsec:fluctuation-determinant}

The fluctuation determinant of the non-zero modes is defined as
\begin{equation}
\ee^{D} \equiv \int\mathcal{D}\left[v',\widetilde{v}'\right] \ee^{-\delta S_{\np}\left[v',\widetilde{v}'\right]},
\label{eq:FD-1}
\end{equation}
where $v'$ and $\widetilde{v}'$ exclude the zero modes, and $\delta S_{\np}$ is given by \cref{eq:Gaussian-fluctuation-sector-decomposition,eq:diffuson-Gaussian-actions,eq:cooperon-Gaussian-actions}. The measure $\mathcal{D}[v',\widetilde{v}']$ integrates over the independent nonzero-mode coefficients subject to \cref{eq:v-field-symmetry}.
Since the measure of $v'$ and $\widetilde{v}'$ is flat, the functional integral in \cref{eq:FD-1} can be evaluated readily via the fluctuation determinant of the operators $\widehat{O}^{(a)}_{\rho,s}$, and we obtain
\begin{equation}
\ee^{D}=\frac{\left\{ \det'\left[\dfrac{\sigma}{4}\widehat{O}^{(1)}\right]\right\} ^{4}}{\left\{ \det'\left[\dfrac{\sigma}{4}\widehat{O}^{(0)}\right]\right\} ^{3}\det'\left[\dfrac{\sigma}{4}\widehat{O}^{(2)}\right]}.
\label{eq:FD-2}
\end{equation}
Here in \cref{eq:FD-2}, the denominator and numerator arises from the functional integral of the commuting and Grassmann fields, respectively, and prime in $\det'$ indicates that the zero modes are excluded from the functional determinant.

The functional determinant in \cref{eq:FD-2} can be evaluated via the spectral decomposition of the operators $\widehat{O}^{(a)}_{\rho,s}$, and we obtain
\begin{equation}
D = 4 D^{(1)} - D^{(2)},
\label{eq:FD-3}
\end{equation}
where
\begin{equation}
D^{(a)}=\sum^{\infty}_{J=1}\left[d^{(a)}_{J}\ln\left(\frac{\sigma}{4}E^{(a)}_{J}\right)-d^{(0)}_{J}\ln\left(\frac{\sigma}{4}E^{(0)}_{J}\right)\right].
\label{eq:FD-4}
\end{equation}
Both sums in \cref{eq:FD-4} are ultraviolet divergent.  
We thus employ the Pauli-Villars regularization scheme \cite{PV1949:RMP} to evaluate the sum
\cite{tHooft1976:PRD,Pruisken2005:AP,Tian2016:PRB,Burmistrov2024:PRB}.  
For this purpose, we introduce Pauli-Villars regulator fields with dimensionless 
masses $\MM_{i}$ and alternating metric $\widehat{e}_{i}$, $i=0,1,\cdots, f$ statisfying 
$\widehat{e}_{0}=1$, $\MM_{0}=0$, and $\MM_{i}\gg1$ for $i\geqslant 1$. Besides, the following constraints are imposed on the regulator masses and metrics \cite{PV1949:RMP,tHooft1976:PRD,Pruisken2005:AP,Tian2016:PRB,Burmistrov2024:PRB}:
\begin{subequations}
\label{eq:Hooft-constraints}
\begin{align}
\sum_{i=0}^{f}\widehat{e}_{i} & =0,\\
\sum_{i=0}^{f}\widehat{e}_{i}\MM_{i}^{k} & =0, \quad 1\leqslant k\leqslant f-1,\\
\sum_{i=1}^{f}\widehat{e}_{i}\ln\MM_{i} & =- \ln\MM.
\end{align}
\end{subequations}
The regularized action $\delta S_{\np}$ is then defined as 
\begin{equation}
\delta S_{\np,\reg} = \delta S_{\np} + \sum_{i=1}^{f}\widehat{e}_{i}\delta S_{\np,i}\left[\MM_{i}\right].
\label{eq:delta-S-reg}
\end{equation}
Here, the $\delta S_{\np,i}\left[\MM_{i}\right]$ takes the same form as $\delta S_{\np}$, but with the replacement $\widehat{O}^{(a)}\to\widehat{O}^{(a)}+\MM_{i}^{2}$. Consequently, the regularized $D^{(a)}$ is defined as
\begin{equation}
\begin{aligned}
D^{(a)}_{\reg}\left(N\right)= & \sum^{N}_{J=1}\left[d^{(a)}_{J}\ln\left(\frac{\sigma}{4}E^{(a)}_{J}\right)-d^{(0)}_{J}\ln\left(\frac{\sigma}{4}E^{(0)}_{J}\right)\right]\\
& +\sum^{f}_{i=1}\widehat{e}_{i}\sum^{N}_{J=0}\Bigg\{ d^{(a)}_{J}\ln\left[\frac{\sigma}{4}\left(E^{(a)}_{J}+\MM^{2}_{i}\right)\right]\\
& \hspace{4em}-d^{(0)}_{J}\ln\left[\frac{\sigma}{4}\left(E^{(0)}_{J}+\MM^{2}_{i}\right)\right]\Bigg\},
\end{aligned}
\label{eq:FD-5}
\end{equation}
where we have truncated the sum at a common angular-momentum cutoff $N$ that is much larger than $\MM_{i}$. 
Moreover, the physical fluctuation determinant in \cref{eq:FD-2} is primed and starts at $J=1$, 
whereas a massive regulator has no collective coordinate and its lifted $J=0$ multiplet must
be retained. 

To extract the regulator contributions in the \cref{eq:FD-5}, we may consider the logarithm as a slowly varying function, and approximate the sum by means of the Euler-Maclaurin formula \cite{tHooft1976:PRD},
\begin{equation}
\sum_{J=1}^{N}f(J)\approx \int_{0}^{N}\dd x f(x)+\left[\frac{1}{2}f(x)+\frac{1}{12}f'(x)+\cdots\right]_{0}^{N}.
\end{equation}
Finally, we take the limit $N\to\infty$ and obtain the regularized $D^{(a)}$ as \cite{Pruisken1987_1:NPB,Pruisken2005:AP,Burmistrov2024:PRB}
\begin{subequations}
\label{eq:FD-6}
\begin{align}
D^{(1)}_{\reg} = & -\ln\frac{\sigma}{4}-\ln\MM+\frac{3}{2}-2\ln2,\\
D^{(2)}_{\reg} = & -2\ln\frac{\sigma}{4}-2\ln\MM+4-\ln2-3\ln3,
\end{align}
\end{subequations}
and the regularized fluctuation determinant of the nonzero modes is
\begin{equation}
\ee^{D_{\reg}}=\frac{27\ee^{2}}{8\sigma^{2}}\MM^{-2}.
\label{eq:FD-7}
\end{equation}
This result holds for $\alpha=\dd,\cc$ and is independent of $s$ because
reversing the instanton orientation does not change the spectrum.

A salient feature of \cref{eq:FD-7} is the residual ultraviolet dependence
$\MM^{-2}$. Unlike the situation of the class A \cite{Pruisken1987_2:NPB,Pruisken2005:AP,Tian2016:PRB}, where the $\ln\MM$ divergence cancels in $D_{\reg}$, here the $\ln\MM$ divergence remains in the final result. 
The semiclassical instanton action $S_{\mathrm{cl}}$ is therefore renormalized by the non-zero-mode fluctuations, which can be written as 
\begin{equation}
\sigma(\MM)=\sigma+\frac{1}{\pi}\ln\MM.
\label{eq:np-WAL}
\end{equation}
We immediately recognize that the logarithmic divergence in the regulator mass $\ln\MM$ is a manifestation of the weak-antilocalization effect arising from the one-loop perturbative RG equation for symplectic class \cite{LuHZ2011:PRL,LuHZ2012:PRB,Tian2012:PRB}.  By contrast, for the unitary class, the cancellation of the $\ln\MM$ divergence in $D_{\reg}$ \cite{Pruisken2005:AP,Tian2016:PRB} reflects the well-known vanishing of the one-loop RG $\beta$ function \cite{Efetov1996:SUSY}. 
It is also instructive to contrast this structure with its counterpart in symmetry class C \cite{Burmistrov2024:PRB}. In that case, the ultraviolet logarithm generates the one-loop  weak-localization correction of the dimensionless longitudinal spin conductivity $g$, while the complete instanton contribution to the beta function carries a prefactor proportional to
$(\pi g)^{3}\ee^{-\pi g}$ \cite{Burmistrov2024:PRB}. 

\subsection{Constrained Instantons and Infrared Regularization}

With the functional measure on the instanton manifold and the nonzero-mode fluctuation determinant in hand, we can now write down the complete one-instanton contribution to the functional average of an observable $\mathcal{O}[Q]$ in \cref{eq:non-perturbative-functional-average} as
\begin{equation}
\begin{aligned}
\mathcal{O}_{\np}\equiv\sum_{\alpha,s} & \int\frac{16\ee^{2}}{\pi^{4}\sigma^{2}}\frac{\dd\lambda}{\lambda^{3}}\dd^{2} \boldsymbol{x}_{0}\dd\phi\,\dd\Xi\,\dd\Omega_{G/K}\,\\
& \times \mathcal{O}\left[Q_{\alpha,s}\right]\ee^{-2\pi\sigma\left(\MM\right)+\ii s\theta-\eta\Str\left(\Lambda Q_{\alpha,s}\right)}.
\end{aligned}
\end{equation}

We next isolate the effect of the finite symmetry-breaking parameter
$\eta$.  Using the factorization
$T=T_{0}T_{1}=h u_{0}uT_{1}$ introduced above, $T_{0}\in K$ commutes
with $\Lambda$, whereas $T_{1}\in G/K$ rotates the vacuum approached at
spatial infinity.  At leading logarithmic accuracy, azimuthal integration
of the zero-frequency instanton profile gives
\begin{equation}
\int_{\Omega}\dd^{2} \boldsymbol{x}\,
\Lambda_{\alpha,s}(\boldsymbol{x})
=\Omega\Lambda
-2\pi\lambda^{2}\ln\left(\frac{\Omega}{\lambda^{2}}\right)
\Lambda\EE_{\ff}.
\label{eq:finite-eta-integrated-instanton-profile}
\end{equation}
The omitted terms carry a nonzero azimuthal phase and vanish under the
angular integral.  The finite constant inside the logarithm depends on
the infrared geometry and is immaterial at this accuracy.  The stabilizer
$h$ and the internal phase $u_{0}$ drop out, while the BF-odd orientation
$u$ remains in the localized part.  Consequently,
\begin{equation}
\begin{aligned}
\eta\Str\left(\Lambda Q_{\alpha,s}\right)
=&\eta\Omega\,
\str\left(\Lambda T_{1}^{-1}\Lambda T_{1}\right)\\
&\hspace{-4em}-2\pi\eta\lambda^{2}
\ln\left(\frac{\Omega}{\lambda^{2}}\right)
\str\left[
\Lambda\left(uT_{1}\right)^{-1}
\left(\Lambda\EE_{\ff}\right)
\left(uT_{1}\right)
\right].
\end{aligned}
\label{eq:finite-eta-instanton-action}
\end{equation}
The first term is extensive and therefore localizes the boundary-vacuum
coordinate at $T_{1}=\Id$ when the thermodynamic limit is taken at fixed
$\eta>0$.
It then follows that the finite-$\eta$ contribution is given by
\begin{equation}
\left.
\eta\Str\left(\Lambda Q_{\alpha,s}\right)
\right|_{T_{1}=\Id}
=8\pi\eta\lambda^{2}
\ln\left(\frac{\Omega}{\lambda^{2}}\right),
\label{eq:finite-eta-localized-action}
\end{equation}
independently of the channel $\alpha$ and orientation $s$,
and becomes divergent in the infrared limit $\Omega\to\infty$.  
The logarithmic infrared growth signals
that a finite $\eta$ requires a constrained-instanton tail, and the
zero-frequency configuration determines its short-distance core for 
$\lambda\ll\sqrt{\sigma/\eta}$.

Following the constrained-instanton construction
\cite{Pruisken2005:AP,Tian2016:PRB}, we retain the scale $\lambda$ as a
collective coordinate but allow the profile to relax at large distances.
The area-extensive part of the frequency action pins the boundary-vacuum
coordinate to $T_{1}=\Id$.  A constrained representative may consequently
be written as
\begin{equation}
Q'_{\alpha,s}
=T_{0}^{-1}R_{\alpha,s}^{\prime-1}\Lambda
R'_{\alpha,s}T_{0},
\label{eq:constrained-instanton-Q}
\end{equation}
where $T_{0}$ represents a point of the residual orbit $K/H$ and obeys
$[T_{0},\Lambda]=0$, while $R'_{\alpha,s}$ is obtained from
\cref{eq:instanton-e-rotations} through the replacement
\begin{equation}
\lambda^{2}\to\lambda^{2} f\left(z_{\mathrm{r}}, \widetilde{\eta}\right)
\label{eq:constrained-instanton-profile-substitution}
\end{equation}
in $e_{0}$ and $e_{1}$. For the radial problem in this subsection,
we introduce the dimensionless variables
\begin{equation}
z_{\mathrm{r}}=\frac{\left|\boldsymbol{x}-\boldsymbol{x}_{0}\right|^{2}}{\lambda^{2}},
\quad
\widetilde{\eta}=\frac{8\eta\lambda^{2}}{\sigma}.
\label{eq:constrained-instanton-variables}
\end{equation}
The real profile $f(z_{\mathrm{r}},\widetilde\eta)$ is subject to
\begin{equation}
f(z_{\mathrm{r}},0)=1,
\quad
f(0,\widetilde\eta)=1,
\quad
f(\infty,\widetilde\eta>0)=0.
\label{eq:constrained-instanton-boundary-conditions}
\end{equation}
The second condition fixes the core scale and is the constraint that
prevents the configuration from collapsing under a dilation.

Substitution into the diffusive action in \cref{eq:action-1} gives the
radial functional
\begin{equation}
\begin{aligned}
S_{d}=\pi\sigma\int_{0}^{\infty}\dd z_{\mathrm{r}}
\frac{f}{(z_{\mathrm{r}}+f)^{2}}
\left[
1+\left(1-\frac{z_{\mathrm{r}}\partial_{z_{\mathrm{r}}}f}{f}\right)^{2}
+\widetilde{\eta}(z_{\mathrm{r}}+f)
\right].
\end{aligned}
\label{eq:constrained-instanton-radial-action}
\end{equation}
For $\widetilde\eta=0$ and $f=1$, the diffusive action $S_{d}$ in 
\cref{eq:constrained-instanton-radial-action} reduces to $2\pi\sigma$.

It is convenient to introduce the polar angle of the compact instanton
through $\tan\frac{F}{2}=\sqrt{f/z_{\mathrm{r}}}$.
The radial functional then becomes
\begin{equation}
\begin{aligned}
S_{d} =\pi\sigma\int_{0}^{\infty}\dd z_{\mathrm{r}}
\left[
z_{\mathrm{r}}\left(\partial_{z_{\mathrm{r}}}F\right)^{2}
+\frac{\sin^{2}F}{4z_{\mathrm{r}}}
+\frac{\widetilde\eta}{2}\left(1-\cos F\right)
\right],
\end{aligned}
\label{eq:constrained-instanton-polar-action}
\end{equation}
with $F(z_{\mathrm{r}}\to0)=\pi$ and $F(z_{\mathrm{r}}\to\infty)=0$.  Away from the constrained core, its
Euler equation is
\begin{equation}
\partial_{z_{\mathrm{r}}}^{2}F+\frac{1}{z_{\mathrm{r}}}\partial_{z_{\mathrm{r}}}F
-\frac{\sin F\cos F}{4z_{\mathrm{r}}^{2}}
-\frac{\widetilde\eta}{4z_{\mathrm{r}}}\sin F=0.
\label{eq:constrained-instanton-polar-equation}
\end{equation}
The detailed interpolation near the core depends on the implementation of
the scale constraint, but the infrared tail and its logarithmic action do
not.

For $\widetilde\eta z_{\mathrm{r}}\gg1$, linearizing
\cref{eq:constrained-instanton-polar-equation} and matching to the
zero-frequency profile in the overlap region gives
\begin{equation}
F(z_{\mathrm{r}})\simeq
2\sqrt{\widetilde\eta}\,
K_{1}\left(\sqrt{\widetilde\eta z_{\mathrm{r}}}\right),
\label{eq:constrained-instanton-Bessel-tail}
\end{equation}
where $K_{1}(z)$ is the modified Bessel function of the second kind,
and hence
\begin{equation}
f(z_{\mathrm{r}},\widetilde\eta)\simeq
\frac{\pi}{2}\sqrt{\widetilde\eta z_{\mathrm{r}}}\,
\ee^{-2\sqrt{\widetilde\eta z_{\mathrm{r}}}}.
\label{eq:constrained-instanton-profile-tail}
\end{equation}
In the intermediate range $1\ll z_{\mathrm{r}}\ll\widetilde\eta^{-1}$, the same
matched solution gives, to logarithmic accuracy,
\begin{equation}
f(z_{\mathrm{r}},\widetilde\eta)
=1+\frac{\widetilde\eta z_{\mathrm{r}}}{2}
\ln\left(\widetilde\eta z_{\mathrm{r}}\right)
+\mathscr{O}(\widetilde\eta z_{\mathrm{r}}).
\label{eq:constrained-instanton-intermediate-profile}
\end{equation}
Thus the instanton is exponentially cut off beyond
\begin{equation}
L_{\eta}\sim\sqrt{\frac{\sigma}{\eta}}.
\label{eq:constrained-instanton-length}
\end{equation}
Replacing the system size by this dynamical infrared scale yields
\begin{equation}
S_{d}[Q'_{\alpha,s}]
=2\pi\sigma
+8\pi\eta\lambda^{2}
\ln\left(\frac{\sigma}{\eta\lambda^{2}}\right)
+\mathscr{O}\left(\eta\lambda^{2}\right).
\label{eq:constrained-instanton-action-leading-log}
\end{equation}
The correction is positive, is independent of $\alpha$ and $s$, and
vanishes as $\eta\to0^{+}$ at fixed $\lambda$.  The topological term is
unchanged by the smooth radial deformation because the core and boundary
values of $F$ remain fixed.

\subsection{Instanton Correction to the Longitudinal Conductivity}
\label{subsec:np-RG}

The preceding analysis regularizes the infrared divergence of the finite-$\eta$ action at fixed instanton size through the constrained-instanton construction. The finite $\eta$ term in the action restrict the $T_{1}$ integral to the vicinity of $T_{1}=\Id$. Eventually, upon taking the limit $\eta\to0$, the one-instanton contribution to the functional average of an observable $\mathcal{O}[Q]$ can be written as
\begin{equation}
\begin{aligned}
\mathcal{O}_{\np}\equiv\sum_{\alpha,s} \int\frac{16\ee^{2}}{\pi^{4}\sigma^{2}}\frac{\dd\lambda}{\lambda^{3}}\dd^{2} \boldsymbol{x}_{0}\dd\phi\,\dd\Xi 
\mathcal{O}\left[Q_{\alpha,s}\right]\ee^{-2\pi\sigma\left(\MM\right)+\ii s\theta},
\end{aligned}
\label{eq:np-fixed-boundary-functional-average}
\end{equation}
in which $Q_{\alpha,s}=\left(u_{0}u\right)^{-1}\Lambda_{\alpha,s}\left(u_{0}u\right)$.

Having established the one-instanton measure, we now use
\cref{eq:np-fixed-boundary-functional-average} to extract the
nonperturbative correction to the longitudinal conductivity.
The interpretation of this calculation requires some care. The two
contributions in \cref{eq:Kubo-2a} arise from the response to the same
background rotation and must therefore be renormalized consistently.
Nevertheless, their individual scaling properties need not coincide
with those of the complete conductivity response. 
In particular, the local product of two $Q$ matrices appearing 
in the first term can mix with other composite operators having 
the same symmetry properties. Its expectation value on an instanton 
configuration therefore cannot be directly identified with the 
renormalization of $\sigma$ without accounting for such operator mixing. 

The relevant criterion is closure under operator mixing. To state this
criterion, let $\{\mathcal{O}_{i}\}$ be a complete basis of operators in the
symmetry sector under consideration, and let $\mathcal{R}$ denote
an RG transformation acting as $\mathcal{R}[\mathcal{O}_{i}]=\sum_{j}\mathsf{Z}_{ij}\mathcal{O}_{j}$, where $\mathsf{Z}$ is the operator-mixing matrix. 
At a fixed point, a nonzero linear combination
$\mathcal{O}_{c}=\sum_{i}c_{i}\mathcal{O}_{i}$ is an RG eigenoperator,
satisfying $\mathcal{R}[\mathcal{O}_{c}]=Z_{c}\mathcal{O}_{c}$,
if and only if $c^{\T}\mathsf{Z}=Z_{c}c^{\T}$, where $Z_{c}$ is the
corresponding scalar RG eigenvalue. Nevertheless, 
the constituent operators $\mathcal{O}_{i}$ need not
themselves be RG eigenoperators. 
This criterion underlies the classification of composite scaling
operators without gradients in replica NL$\sigma$Ms
\cite{Hof1986:NPB} and their construction in the supersymmetric
formulation \cite{Gruzberg2013:PRB}, where the operator basis
and mixing coefficients must be determined consistently with
the graded symmetry and constraints of the target space.

For the conductivity response, the relevant closure condition applies to the complete operator insertion in the functional integral, rather than to its individual constituents. Denote the complete insertion in \cref{eq:Kubo-2a} by $\mathcal{K}_{\sigma}[Q]$, and its local (diamagnetic) and current--current contributions by $\mathcal{K}_{\mathrm{dm}}[Q;\sigma]$ and $\mathcal{K}_{\mathrm{jj}}[Q;\sigma]$, respectively, including their explicit prefactors. Both contributions arise from the same source-coupled action. Upon integrating out the fast fluctuations, the leading two-gradient effective action retains its original source-covariant structure, with $\sigma$ replaced by the running conductivity $\tsg$, provided that no additional independent operators are generated at this order. The complete conductivity response therefore retains its original form,
\begin{equation}
\begin{aligned}
\mathcal{R}\left\{\mathcal{K}_{\sigma}[Q]\right\}
&=\mathcal{K}_{\tsg}[Q_{0}]+\cdots\\
&=\mathcal{K}_{\mathrm{dm}}[Q_{0};\tsg]
+\mathcal{K}_{\mathrm{jj}}[Q_{0};\tsg]+\cdots,
\end{aligned}
\label{eq:conductivity-background-field-closure}
\end{equation}
where $Q_{0}$ is a reference field for the slow modes, and the ellipses denote higher-order contributions in the gradient expansion.

The current--current contribution provides a convenient structure
for determining this running coupling. Before spatial integration,
this contribution contains current insertions at two independent points, whereas
the diamagnetic contribution $\mathcal{K}_{\mathrm{dm}}[Q;\sigma]$ is local. 
In a local Wilsonian RG scheme, coarse graining a local insertion generates local
operators and their derivative expansion, but does not generate
a genuinely separated-point current product. Conversely, the
current--current product can generate local contact terms when its
insertion points approach one another. 
This one-way mixing allows the renormalization of the separated-point sector to be determined independently of the detailed mixing among local operators. Provided that this sector determines the running conductivity, its scale dependence can thus be extracted without computing every local operator-mixing coefficient.

The current--current term is also the natural starting point
for the leading semiclassical calculation. The measure in
\cref{eq:np-fixed-boundary-functional-average} carries a factor
$\sigma^{-2}$, while the local and current--current insertions
carry factors $\sigma$ and $\sigma^{2}$, respectively.
At fixed infrared regularization, their classical contributions
therefore enter at relative orders $\sigma^{-1}$ and unity.

We now apply the above formalism to \cref{eq:Kubo-2a}.
Retaining the current--current contribution $\mathcal{K}_{\mathrm{jj}}[Q;\sigma]$ in \cref{eq:Kubo-2a},
substitution into \cref{eq:np-fixed-boundary-functional-average} gives
\begin{equation}
\delta\sigma_{\np}
=-\frac{256\ee^{2}}{\pi}\int\frac{\dd\lambda}{\lambda}\ee^{-2\pi\sigma\left(\MM\right)}\cos\theta.
\label{eq:sigma-np-1}
\end{equation}
Here the center integration contributes $\Omega$, which cancels the
inverse area in the Kubo formula.  The explicit $\sigma^{2}$ of the
current insertion likewise cancels the $\sigma^{-2}$ in the
one-instanton measure, yielding a net algebraic prefactor of $\sigma^{0}$.  

For the kinetic contributions to the mixed response in \cref{eq:Kubo-2b},
integrating the first insertion over the Grassmannian variables gives zero. 
Together with the vanishing mixed-current phase integral, this gives
\begin{equation}
\delta\theta_{\np} =0.
\label{eq:np-mixed-kinetic-response}
\end{equation}
This result is remarkable, implying that the topological angle $\theta$ is not renormalized at this order, and only takes discrete values $0$ and $\pi$.
Consequently, the $\cos\theta$ factor in \cref{eq:sigma-np-1} is independent of the instanton scale $\lambda$ and can thus be taken outside the integral.
\section{RG Equation of the Two-Dimensional Symplectic Class}
\label{sec:RGE-AII}

In \cref{eq:sigma-np-1}, the integration over the instanton size $\lambda$ exhibits an infrared divergence. To extract the scale dependence associated with this divergence, we introduce a finite upper cutoff $\widetilde{\lambda}$ and define the corresponding running conductivity $\tsg(\widetilde{\lambda})$. Here, $\lambda$ denotes the instanton size, while $\widetilde{\lambda}$ serves as the RG length scale. We choose $\widetilde{\lambda}_{0}$ as the reference scale, with the bare conductivity $\sigma$ defined at the microscopic transport length $\ell$.

Within our formulation, the conductivity receives both perturbative and nonperturbative corrections,
\begin{equation}
\tsg=\sigma+\delta\sigma_{\mathrm{p}}+\delta\sigma_{\mathrm{np}}.
\end{equation}
Accordingly, we decompose its beta function into perturbative and nonperturbative contributions,
\begin{equation}
\beta(\tsg,\theta)
\equiv \frac{\dd\ln\tsg}{\dd\ln\widetilde{\lambda}}
=\beta_{\mathrm{p}}(\tsg)+\beta_{\mathrm{np}}(\tsg,\theta).
\end{equation}

At one-loop order, the perturbative correction is
\begin{equation}
\delta\sigma_{\mathrm{p}}(\lambda)
=\frac{1}{\pi}\ln\frac{\lambda}{\ell}.
\end{equation}
The conductivity renormalized by perturbative fluctuations alone is therefore
$\sigma_{\mathrm{p}}(\lambda)\equiv \sigma+\delta\sigma_{\mathrm{p}}(\lambda)$,
which gives $\beta_{\mathrm{p}}(\sigma_{\mathrm{p}})
=\frac{1}{\pi\sigma_{\mathrm{p}}}$.

An important observation follows from \cref{eq:np-WAL}. The one-loop correction to the instanton action exhibits the same logarithmic renormalization as the perturbative correction to the conductivity, upon relating the Pauli--Villars regulator to the corresponding length scale. In the normalization adopted here, this identification is expressed schematically as $\MM\sim\lambda/\ell$ for an instanton of size $\lambda$. This agreement suggests that perturbative fluctuations around the trivial and instanton saddle points can be incorporated through the same scale-dependent conductivity.

Motivated by this observation, we adopt the RG-improvement ansatz that the running conductivity also governs the renormalization of the instanton action beyond the explicit one-loop matching. At leading instanton order, the conductivity evaluated at the infrared cutoff $\widetilde{\lambda}$ takes the form
\begin{equation}
\tsg(\widetilde{\lambda})=
\sigma_{\mathrm{p}}(\widetilde{\lambda})
-\frac{256\ee^{2}}{\pi}\cos\theta
\int_{\widetilde{\lambda}_{0}}^{\widetilde{\lambda}}
\frac{\dd\lambda}{\lambda}
\ee^{-2\pi\sigma_{\mathrm{p}}(\lambda)}.
\end{equation}

To obtain a self-consistent RG equation, we now replace the perturbatively renormalized conductivity $\sigma_{\mathrm{p}}(\lambda)$ in the instanton weight by the full running conductivity $\tsg(\lambda)$. The resulting integral equation is
\begin{equation}
\tsg(\widetilde{\lambda})=
\tsg(\widetilde{\lambda}_{0})
+\frac{1}{\pi}
\ln\frac{\widetilde{\lambda}}{\widetilde{\lambda}_{0}}
-\frac{256\ee^{2}}{\pi}\cos\theta
\int_{\widetilde{\lambda}_{0}}^{\widetilde{\lambda}}
\frac{\dd\lambda}{\lambda}
\ee^{-2\pi\tsg(\lambda)}.
\end{equation}
The conductivity on the right-hand side is thus evaluated self-consistently at each intermediate instanton scale $\lambda$, rather than being fixed by the bare coupling or its perturbative approximation alone.

Differentiating this equation with respect to $\ln\widetilde{\lambda}$ yields the RG equation in \cref{eq:intro-instanton-beta}.
This expression incorporates the perturbative weak-antilocalization correction and the leading nonperturbative instanton contribution within a self-consistent RG framework.
For readers more familiar with the replica formalism,
we present a complementary derivation in \cref{app:comp-replica},
which reproduces the same leading-order beta function in the
replica limit. An interesting extension would be to investigate the interplay
between electron--electron interactions and nonperturbative effects
in determining conductivity scaling and localization.
\section{Discussion and Outlook}
\label{sec:Discussion}

Topological defects and topological terms lie at the heart of modern
theoretical physics, playing a central role in shaping nonperturbative
phenomena across condensed matter, high-energy, and mathematical physics. 
In condensed matter systems, their influence spans defect-mediated 
Kosterlitz--Thouless transitions \cite{Berezinskii1971:JETP,Kosterlitz1973:JPC,Kosterlitz1974:JPC,Halperin1978:PRL,Nelson1979:PRB,Young1979:PRB}
and vortex dynamics \cite{Ao1993:PRL,Thouless1996:PRL,Ao1999:PRB}, as well as
quantum criticality in spin chains
\cite{Haldane1983:PLA,Affleck1985:NPB,Affleck1987:PRB,Shankar1990:NPB,Oshikawa2017:PRL,Zirnbauer2024:arXiv}
and the integer quantum Hall plateau transition
\cite{Pruisken2005:AP,Pruisken2007:AP,Pruisken2010,Bondesan2017:NPB,Zirnbauer2019:NPB}.
In quantum field theory and high-energy physics, instantons, monopoles, and
topological terms not only uncover nonperturbative vacuum structure and
confinement mechanisms in Yang--Mills and related gauge theories
\cite{Belavin1975:PLB,tHooft1976:PRD,Callan1976:PLB,Polyakov1977:NPB,Callan1977:PLB,Seiberg1994:NPB,He2014:PLB}
and govern nontrivial infrared dynamics and nonperturbative RG flows
\cite{Witten1983:NPB,Witten1984:CMP,Novikov1983:NPB,Novikov1984:PLB,Seiberg1988:PLB},
but also inspire topological field theories
\cite{Witten1988:CMP,Witten1994:MRL,Witten1989:CMP} with deep connections to
knot theory and four-manifold geometry. Crucially, these theoretical concepts
are complemented by direct experimental observations, ranging from
Berezinskii--Kosterlitz--Thouless transitions in two-dimensional superfluids
\cite{Bishop1978:PRL,Hadzibabic2006:Nature} to quantum simulations
of synthetic topological vacua \cite{Li2022:PRL} and topological-angle-controlled
confinement dynamics \cite{Zhang2025:NatPhys}.

In this work, we have investigated the nonperturbative contribution
of instantons to conductivity renormalization in the
two-dimensional class-AII NLS$\sigma$M. By evaluating the Gaussian
fluctuations and the collective-coordinate measure, we obtain
an explicit leading instanton correction to the conductivity
flow. Its dependence on the discrete topological angle provides
a direct connection between the topological weight of field
configurations and their contribution to transport: instantons
oppose weak antilocalization for $\theta=0$ and reinforce it
for $\theta=\pi$. The resulting beta function thus identifies
a nonperturbative mechanism that distinguishes the conventional
and topological theories, despite their identical perturbative
expansions.

These results complement earlier investigations of topology in
the symplectic class. A topological term was identified in the 
effective theory of disordered Dirac fermions \cite{Ostrovsky2007:PRL,Ostrovsky2007:EPJS,Konig2013:PRB}, 
and its $\ZZ_{2}$ character was related to a global anomaly of
the underlying fermionic theory \cite{Furusaki2007:PRL}. Building on this
topological structure, the present calculation determines an
explicit instanton contribution to conductivity renormalization.
For $\theta=\pi$, the beta function in
\cref{eq:intro-instanton-beta} remains positive within the
retained approximation and therefore does not reproduce the
flow with two finite-conductivity fixed points proposed in
Ref. \cite{Ostrovsky2007:PRL}. This tendency is consistent with
numerical studies of disordered massless Dirac fermions
\cite{Bardarson2007:PRL,Nomura2007:PRL}.

\subsection{Effects of Lower-Dimensional Topological Defects}

In addition to smooth instanton configurations associated with the second homotopy group, the class-AII NLS$\sigma$M also admits $\ZZ_{2}$ vortices associated with the first homotopy group of the target manifold. A vortex-based description of the two-dimensional symplectic Anderson transition has been developed through an expansion around replica number $N=1$, yielding coupled RG flows for the conductivity and vortex fugacity \cite{FuLiang2012:PRL}. However, on the surface of a three-dimensional strong topological insulator, the $\ZZ_{2}$ topological term has been argued to suppress vortex contributions to conductivity renormalization \cite{Konig2013:PRB}. This provides a justification for focusing on smooth instanton configurations without introducing an independent vortex-fugacity sector in the topologically nontrivial regime considered here.

Vortices nevertheless play an important role in other symmetry classes, particularly the chiral classes AIII, BDI, and CII. In these classes, vortex proliferation provides a nonperturbative mechanism for Anderson localization, while the Wess--Zumino term in class AIII and the $\ZZ_{2}$ topological term in class CII can suppress vortex-induced localization \cite{Konig2012:PRB}. The latter topological term has also been independently derived from disordered Dirac fermions with preserved chiral and time-reversal symmetries \cite{Ryu2012:PRB-CII}.
In contrast to these strong-topology effects, a one-dimensional weak topological term introduces orientation-dependent Berry phases for vortex--antivortex pairs, leading to their spatial polarization and the proposal of a quasi-localized phase \cite{Zhao2024:PRL}. Subsequent numerical and RG studies, including class CII, have revealed anisotropic critical scaling while raising questions about whether the apparent quasi-localized regime constitutes a distinct phase in two dimensions, highlighting the need for anisotropic finite-size scaling \cite{Kuang2025:arXiv}.
These results illustrate how low-dimensional topological defects can fundamentally alter localization behavior, with their effects depending sensitively on the symmetry class and the underlying topological structure.

\subsection{Multi-Instanton Effect}

The principal limitation of the present analysis is its
restriction to the dilute-instanton regime. The fixed point
and the exponent $\nu=1/2$ inferred for $\theta=0$ follow from
extrapolating the approximate beta function to conductivities
of order unity, where the expansion is no longer controlled.
The discrepancy with numerical estimates therefore motivates
further investigation of both higher-order fluctuations around the instanton and
configurations containing multiple instantons \cite{Weidenmuller1988:NPB}. In particular,
a systematic extension must account for correlations and
interactions between instantons and anti-instantons, beyond
the exponentiation of independent saddle contributions.
Determining whether these effects can provide a quantitatively 
reliable description of the symplectic Anderson transition lies 
beyond the scope of the present work but represents a promising 
direction for future investigation.

A broader perspective on this problem is offered by the AGT
correspondence, which relates Liouville conformal blocks to
instanton partition functions of four-dimensional
$\mathcal{N}=2$ supersymmetric Yang-Mills theories of gauge group $\mathrm{SU}(2)$
\cite{Alday2010:LMP}. Using this correspondence, recent work
has related instanton proliferation to forbidden singularities
in correlation functions of two-dimensional conformal field
theories \cite{Xu2026:arXiv-1,Xu2026:arXiv-2}. Although this construction concerns
a different field theory, it illustrates how summing instanton
sectors can reveal collective behavior inaccessible to a dilute
approximation.
It is therefore natural to ask whether an analogous
organization of nonperturbative configurations can be developed
for studying the multi-instanton effects in the class-AII and help identify a conformal
description of its transition. Such a connection would require
additional structure beyond the supersymmetric formulation
used for disorder averaging here.

\acknowledgments
This work was supported by the Research Grants Council,
University Grants Committee, Hong Kong under Grant
No. 17301823; and Guangdong Provincial Quantum Science
Strategic initiative (GDZX230005).
B. F. is financially supported by the Guangdong Province Introduced Innovative R\&D Team Program (Grant No. 2023QN10X136), and Guangdong Basic and Applied Basic Research Foundation (No. 2024A1515010430), and the National Natural Science Foundation of China (Grants No. 12504049). B. F. further acknowledges the computational resources from SongShan Lake HPC Center (SSL-HPC) in Great Bay University.
Large language models were used to assist with manuscript editing, figure preparation, and cross-checking algebraic calculations. The authors independently verified all derivations, figures, and text and take full responsibility for the content of this work.

\appendix

\renewcommand{\theequation}{\Alph{section}\arabic{equation}}
\renewcommand{\thefigure}{\Roman{section}\arabic{figure}}

\section{Symbol and Notation Dictionary}
\label[appendix]{app:Dictionary}

This appendix summarizes the symbols and conventions used throughout
this paper, including the local definitions stated in the main text.

\onecolumngrid
\begingroup
\small
\SetTblrTemplate{head}{empty}
\SetTblrTemplate{foot}{empty}
\SetTblrOuter[longtblr]{label=none,entry=none,presep=0pt,postsep=4pt}
\SetTblrInner[longtblr]{rowhead=1,stretch=1.3,rowsep=0pt}

\subsection{Spaces, Labels, and Elementary Operations}
\label[appendix]{app:Spaces-Labels-Elementary-Operations}

\begin{longtblr}{colspec={@{}p{0.20\linewidth}p{0.70\linewidth}@{}}}
\hline
symbol & meaning\\
\hline
$\sigma_{i},\sigma_{0}$ & Pauli matrices and identity in RA space.
The unsubscripted $\sigma$ is the bare longitudinal conductivity,
not an RA matrix.\\
$\tau_{i},\tau_{0}$ & Pauli matrices and identity in tr space.\\
${\bb},{\fbi},{\fb},{\ff}$ & BF blocks in the fixed
boson--fermion ordering.\\
$\EE_{\bb},\EE_{\ff}$ & BF projectors,
$\EE_{\bb}=\diag_{\BF}\left(1,0\right)$ and
$\EE_{\ff}=\diag_{\BF}\left(0,1\right)$.
The product $X\otimes\EE_{\ff}$ embeds an RA--tr operator $X$
in the ff block of the full supermatrix.\\
$\mu,\nu\in\{x,y\}$ & two-dimensional spatial indices.\\
$\dd^{2} \boldsymbol{x},\dd^{2} \boldsymbol{x}_{0}$ & two-dimensional spatial and instanton-center measures,
$\dd^{2} \boldsymbol{x}=\dd x\,\dd y$ and
$\dd^{2} \boldsymbol{x}_{0}=\dd x_{0}\,\dd y_{0}$.\\
$\alpha\in\{{\rm d},{\rm c}\}$ & diffuson or Cooperon instanton
channel.\\
$s=\pm1$ & instanton or anti-instanton orientation.\\
$\rho=\pm1$ & eigenvalue of $\tau_{3}$ in tr space.\\
$a=0,1,2$ & nonnegative charge-sector label of the Gaussian fluctuation operator
$\widehat O_{\rho,s}^{(a)}$; it is not a matrix-block name.\\
$\tr$ & ordinary trace over the remaining internal matrix indices,
$\tr X=\sum_{i}X_{ii}$. \\
$\Tr$ & ordinary trace including the flat spatial integral,
$\Tr X=\int\dd^{2} \boldsymbol{x}\,\tr X(\boldsymbol{x})$.\\
${\rm str},{\rm Str}$ & internal supertrace and supertrace including
the two-dimensional spatial integral, respectively.\\
${}^{\T}$ & supertranspose of an even matrix in BF ordering,
$X=\left(\begin{smallmatrix}A&B\\C&D\end{smallmatrix}\right)_{\BF}$,
$X^{\T}=\left(\begin{smallmatrix}A^{\T}&C^{\T}\\-B^{\T}&D^{\T}\end{smallmatrix}\right)_{\BF}$.
The diagonal blocks are even and the off-diagonal blocks are odd.
On individual blocks and coefficient vectors, ${}^{\T}$ is the ordinary transpose.\\
${}^{*}$ & antilinear graded pseudoconjugation. For odd $\chi,\psi$
and $a,b\in\CC$,
$(a\chi+b\psi)^{*}=a^{*}\chi^{*}+b^{*}\psi^{*}$,
$(\chi\psi)^{*}=\chi^{*}\psi^{*}$, and
$(\chi^{*})^{*}=-\chi$.
Starred and unstarred generators are independent Grassmannian variables.\\
$A^{\dagger}$ & tr-space adjoint
$A^{\dagger}=(A^{*})^{\T}$.  For an odd block,
$(A^{\dagger})^{\dagger}=-A$.\\
$X^{\ddagger}$ & superadjoint of the even BF matrix above,
$X^{\ddagger}=\left(\begin{smallmatrix}
A^{\dagger}&C^{\dagger}\\-B^{\dagger}&D^{\dagger}
\end{smallmatrix}\right)_{\BF}$, with
$(X^{\ddagger})^{\ddagger}=X$.\\
$\overline X$ & full AII charge conjugation,
$\overline X=(\Lambda C_{0})^{\T}X^{\T}(\Lambda C_{0})$.\\

\hline
\end{longtblr}

\subsection{Fields, Rotations, and Collective-Coordinate Forms}

\begin{longtblr}{colspec={@{}p{0.25\linewidth}p{0.65\linewidth}@{}}}
\hline
symbol & meaning\\
\hline
$Q,q,Q_{0},\Lambda$ & full field, fluctuation field, reference field for the slow modes, and RA saddle matrix.\\
$C_{0},{\cal C}_{0}=\Lambda C_{0}$ & internal AII bilinear form
$C_{0}=\diag_{\rm BF}(\ii\tau_{2},\tau_{1})$ and the full form
including the RA metric.\\
$T$ & spatially independent global transformation, or a generic
coset transformation where stated explicitly.\\
$\boldsymbol{\xi}$ & natural coordinates on the global rotation $T$.\\
$R_{\alpha,s}(\boldsymbol{x})$ & spatially dependent instanton
rotation in channel $\alpha$ and orientation $s$.\\
$U_{\alpha,s}=R_{\alpha,s}T$ & instanton-frame transformation,
abbreviated as $U$ when the channel and orientation indices
$\alpha,s$ are suppressed.\\
$\mathfrak t=T{\rm d}T^{-1}$ & global Maurer--Cartan one-form on the
collective-coordinate manifold.\\
$\Theta_{\alpha,s}=U_{\alpha,s}\dd U_{\alpha,s}^{-1}$
& collective-coordinate Maurer--Cartan form in the local instanton frame.\\
$w,v,\widetilde v$ & RA-off-diagonal fluctuation field and its two blocks,
$w=\left(\begin{smallmatrix}0&v\\-\widetilde v&0\end{smallmatrix}
\right)_{\rm RA}$.\\
$v_{\bb,j},v_{\ff,j}$ & real commuting Pauli coefficients in
\cref{eq:v-tr-Pauli-parametrization}; their integration contours are given
in \cref{eq:v-even-integration-contours}.\\
$v_{\fbi,j},v_{\fb,j}$ & Grassmann Pauli coefficients in
\cref{eq:v-tr-Pauli-parametrization}. The symmetry relations for the
fluctuation blocks are given in \cref{eq:v-tilde-BF-components}.\\
$\kt_{\ff}^{++},\kt_{\ff}^{+-},\kt_{\ff}^{-+},\kt_{\ff}^{--}$ & RA blocks of $\kt_{\ff}$.
The diagonal blocks have the Pauli expansion
$\kt_{\ff}^{\pm\pm}=\kt_{\ff,3}^{\pm\pm}\tau_{3}$.\\
$\eta$ & symmetry-breaking or frequency parameter only.\\
$\upsilon,\kappa$ & retarded- and advanced-sector Grassmann coordinate matrices,
with tr-space adjoints $\upsilon^{\dagger},\kappa^{\dagger}$, defined in
\cref{eq:retarded-odd-coordinates,eq:advanced-odd-coordinates}.\\
$\dd\Xi$ & ordered Berezin measure
$\dd\upsilon_{1}\dd\upsilon_{1}^{*}\dd\upsilon_{2}\dd\upsilon_{2}^{*}
\dd\kappa_{1}^{*}\dd\kappa_{1}\dd\kappa_{2}^{*}\dd\kappa_{2}$.\\
$\phi$ & parameter of the internal phase-shift rotation $u_{0}\left(\phi\right)$, with
$\ii\dd\phi=\kt_{\ff,3}^{++}-\kt_{\ff,3}^{--}$
in the diffuson frame.\\
\hline
\end{longtblr}

\subsection{Instanton Profiles and Gaussian Operators}

\begin{longtblr}{colspec={@{}p{0.27\linewidth}p{0.63\linewidth}@{}}}
\hline
symbol & meaning\\
\hline
$\mathbf{r}=\boldsymbol{x}-\boldsymbol{x}_{0}$,
$d=r^{2}+\lambda^{2}$ & relative coordinate and radial denominator.
The roman ${\rm d}$ is an exterior differential and is distinct from
the scalar $d$.\\
$z_{\mathrm{r}}$ & dimensionless radial variable in the constrained-instanton subsection,
$z_{\mathrm{r}}=\left|\boldsymbol{x}-\boldsymbol{x}_{0}\right|^{2}/\lambda^{2}$.\\
$e_{0},e_{1,\rho s}$ & normalized instanton profiles
$e_{0}=\lambda/\sqrt d$ and
$e_{1,\rho s}=(r_{x}+{\rm i}\rho s r_{y})/\sqrt d$.\\
$P_{\rho}$ & tr-space projector
$P_{\rho}=(\tau_{0}+\rho\tau_{3})/2$.\\
$\zeta$ & spherical radial coordinate,
$\zeta=(r^{2}-\lambda^{2})/(r^{2}+\lambda^{2})$.\\
$A_{\mu}^{(s)}$ & instanton connection
$A_{\mu}^{(s)}=R_{\alpha,s}\partial_{\mu}R_{\alpha,s}^{-1}$, with the channel index $\alpha$ suppressed.\\
$D_{\mu}^{(s)},B_{\mu}^{(s)}$ &
$D_{\mu}^{(s)}X=\partial_{\mu}X+[A_{\mu}^{(s)},X]$,
$B_{\mu}^{(s)}=[A_{\mu}^{(s)},\Lambda]$, with $\alpha$ suppressed.\\
$a_{\mu}$ & Abelian connection
$a_{\mu}=\epsilon_{\mu\nu}r_{\nu}/(r^{2}+\lambda^{2})$, with $\epsilon_{xy}=+1$.\\
$\widehat O_{\rho,s}^{(a)}$ & dimensionless spherical Gaussian operator, with planar expression
$\mu^{2}(\mathbf{r})\widehat O_{\rho,s}^{(a)}$. Its formal transpose under
$\mu^{2}(\mathbf{r})\dd^{2}\boldsymbol{x}$ is given in
\cref{eq:Gaussian-fluctuation-operator-transpose}.\\
$\mu(\mathbf{r})$ & scalar conformal factor
$2\lambda/(r^{2}+\lambda^{2})$. Indexed $\mu,\nu$ denote spatial directions.\\
$J,M$ & spectral level of the spherical Gaussian fluctuation operator
and azimuthal quantum number, respectively.\\
$E_{J}^{(a)},d_{J}^{(a)}$ & eigenvalue and degeneracy,
$E_{J}^{(a)}=J(J+a+1)$ and $d_{J}^{(a)}=2J+a+1$.\\
$\varPsi_{J,M}^{(a;\rho,s)}$ & normalized scalar eigenfunction in the
conformal-sphere scalar product.\\
$\left\langle F\right\rangle$ & unnormalized integral over the conformal sphere,
$
\left\langle F\right\rangle
=\int_{-1}^{1}\dd\zeta\int_{0}^{2\pi}\dd\vartheta\,F
$.\\
profile integrals &
$\left\langle1\right\rangle=4\pi$,  $\left\langle e_{0}^{2}\right\rangle=\left\langle|e_{1}|^{2}\right\rangle=2\pi$, $\left\langle e_{0}^{4}\right\rangle=\left\langle|e_{1}|^{4}\right\rangle=4\pi/3$, $\left\langle e_{0}^{2}|e_{1}|^{2}\right\rangle=2\pi/3$.
\\
$\dd\Omega_{G/K}$ & dimensionless invariant reference measure on the boundary-vacuum orbit
$G/K$, with contours and orientation specified in the main text.\\
\hline
\end{longtblr}
\endgroup
\twocolumngrid

\subsection{Construction and Properties of the Purely Odd Coset Representatives}
\label[appendix]{subsec:odd-coset-construction}

This subsection develops the construction of the coset representatives
$u_{1}$ and $u_{2}$ given in
\cref{eq:odd-polynomial-representative} and establishes their symmetry
and reality properties. The retarded and advanced sectors each contain
a copy of the purely odd homogeneous superspace
\begin{equation}
\frac{\SpO(2|2)}{\Sp(2)\times\SO(2)}.
\end{equation}
The denominator is the even subgroup of $\SpO(2|2)$, so the quotient
has superdimension $(0|4)$ and is locally parametrized by four
independent Grassmann coordinates. The two copies are represented
by $u_{1}$ and $u_{2}$, respectively, with their distinct reality
conditions implemented by the coordinate matrices below.

We adopt the graded-pseudoconjugation and superadjoint conventions
summarized above; starred and unstarred coordinates are independent
Grassmannian variables. The retarded-sector coordinates are collected
in the matrix
\begin{equation}
\upsilon=
\begin{pmatrix}
\upsilon_{1}&\upsilon_{2}^{*}\\
\upsilon_{2}&-\upsilon_{1}^{*}
\end{pmatrix}_{\tr},
\qquad
\upsilon^{\dagger}=
\begin{pmatrix}
\upsilon_{1}^{*}&\upsilon_{2}^{*}\\
-\upsilon_{2}&\upsilon_{1}
\end{pmatrix}_{\tr}.
\end{equation}
The advanced contour is parametrized by
\begin{equation}
\kappa=
\begin{pmatrix}
\kappa_{1}&\kappa_{2}\\
\kappa_{2}^{*}&-\kappa_{1}^{*}
\end{pmatrix}_{\tr},
\qquad
\kappa^{\dagger}=
\begin{pmatrix}
\kappa_{1}^{*}&-\kappa_{2}\\
\kappa_{2}^{*}&\kappa_{1}
\end{pmatrix}_{\tr}.
\end{equation}
Equivalently, these matrices obey
\begin{equation}
\upsilon^{*}=-\ii\tau_{2}\upsilon\tau_{1},
\qquad
\kappa^{*}=\ii\tau_{1}\kappa\tau_{2}.
\label{eq:odd-coordinate-reality}
\end{equation}
Introduce the contour-adapted BF generators
\begin{equation}
V_{1}=\begin{pmatrix}0&\upsilon\\\upsilon^{\dagger}&0\end{pmatrix}_{\BF},
\qquad
V_{2}=\begin{pmatrix}0&\ii\kappa^{\dagger}\\-\ii\kappa&0\end{pmatrix}_{\BF}.
\label{eq:odd-BF-generators}
\end{equation}
They satisfy
\begin{equation}
C_{0}^{\T}V_{j}^{\T}C_{0}=-V_{j}
\label{eq:odd-generator-conditions}
\end{equation}
for $j=1,2$.
The two coset representatives can therefore be written as
\begin{equation}
u_{j}=\left(\Id-V_{j}^{2}\right)^{-1/2}\left(\Id+V_{j}\right)
\label{eq:odd-Cayley-representative}
\end{equation}
Since each sector contains four independent odd generators,
$V_{1}^{5}=V_{2}^{5}=0$. The expansion of
\cref{eq:odd-Cayley-representative} thus terminates at fourth order,
yielding the explicit matrices in
\cref{eq:odd-polynomial-representative}.

By construction, the individual representatives and the complete RA matrix
satisfy the current AII reality convention,
\begin{subequations}
\label{eq:odd-RA-reality}
\begin{align}
C_{0}^{\T}u_{j}^{\T}C_{0}=&u_{j}^{-1}, \\
\mathcal{C}_{0}^{\T}u^{\T}\mathcal{C}_{0}=&u^{-1}.
\end{align}
\end{subequations}

Applied to the odd-coset chart in \cref{eq:odd-BF-generators}, these
conventions distinguish the retarded and advanced contours through
$V_{1}^{\ddagger}=-V_{1}$ and $V_{2}^{\ddagger}=V_{2}$.
With $k=\diag_{\BF}\left(\Id,-\Id\right)$, the corresponding real-form
conditions are
\begin{subequations}
\label{eq:odd-real-form-conditions}
\begin{align}
C_{0}^{\T}u_{1}^{\T}C_{0}= & u_{1}^{\ddagger}=u_{1}^{-1},\\
C_{0}^{\T}u_{2}^{\T}C_{0}= & k u_{2}^{\ddagger}k=u_{2}^{-1}.
\end{align}
\end{subequations}
\section{Fluctuation Action}
\label[appendix]{app:fluctuation-action}

This appendix derives the quadratic action underlying
\cref{eq:diffuson-Gaussian-actions,eq:cooperon-Gaussian-actions}
and specifies the independent Pauli coefficients used in
\cref{tab:zero-mode-dictionary}. We work at $\eta=0$ and impose
boundary conditions that eliminate surface terms. Smooth fluctuations
within a fixed topological sector do not change the topological action;
the finite-$\eta$ deformation is treated separately in the main text.

The constraint $Q^{2}=\Id$ restricts infinitesimal variations to
$\delta Q=[Q,\epsilon]$. Stationarity of the gradient action therefore
gives
\begin{equation}
\partial_{\mu}\left(Q\partial_{\mu}Q\right)=0.
\label{eq:stationarity}
\end{equation}
For the rotation $R_{\alpha,s}$ in \cref{eq:instanton-e-rotations}, define
\begin{subequations}
\label{eq:instanton-covariant-derivative}
\begin{align}
A_{\mu}^{(s)}&=R_{\alpha,s}\partial_{\mu}R_{\alpha,s}^{-1},\\
D_{\mu}^{(s)}X&=\partial_{\mu}X+[A_{\mu}^{(s)},X],\\
B_{\mu}^{(s)}&=[A_{\mu}^{(s)},\Lambda].
\end{align}
\end{subequations}
The channel index $\alpha$ is suppressed on $A_{\mu}^{(s)}$,
$D_{\mu}^{(s)}$, and $B_{\mu}^{(s)}$. In the local instanton frame,
the saddle is $q=\Lambda$, and \cref{eq:stationarity} becomes
\begin{equation}
D_{\mu}^{(s)}\left(\Lambda B_{\mu}^{(s)}\right)=0.
\label{eq:instanton-equation}
\end{equation}
Repeated spatial indices are summed over $x,y$.

Expanding \cref{eq:square-root-fast-field} gives
$q=\Lambda+w-\frac{1}{2}\Lambda w^{2}+\mathscr{O}(w^{4})$,
with $\{\Lambda,w\}=0$. Covariant integration by parts and
\cref{eq:instanton-equation} imply
\begin{subequations}
\label{eq:quadratic-covariant-ibp}
\begin{align}
\Str\left(B_{\mu}^{(s)}D_{\mu}^{(s)}w\right)&=0,\\
\Str\left[B_{\mu}^{(s)}D_{\mu}^{(s)}\left(\Lambda w^{2}\right)\right]
&=\Str\left(B_{\mu}^{(s)}B_{\mu}^{(s)}w^{2}\right).
\end{align}
\end{subequations}
Here we used $D_{\mu}^{(s)}B_{\mu}^{(s)}=-\Lambda B_{\mu}^{(s)}B_{\mu}^{(s)}$
and the RA-off-diagonal structure of $w$. The resulting quadratic
fluctuation action is
\begin{equation}
\delta S_{\np}[w]=-\frac{\sigma}{16}\Str\left[
\left(D_{\mu}^{(s)}w\right)^{2}
-B_{\mu}^{(s)}B_{\mu}^{(s)}w^{2}\right].
\label{eq:general-quadratic-action}
\end{equation}

Using the conformal factor $\mu(\mathbf{r})$ defined in
\cref{eq:stereographic-conformal-factor} and the spatial connection
\begin{equation}
a_{\mu}=\frac{\epsilon_{\mu\nu}r_{\nu}}{r^{2}+\lambda^{2}},
\label{eq:fluctuation-background-profiles}
\end{equation}
with $\epsilon_{xy}=+1$, direct differentiation of $R_{\alpha,s}$ gives
\begin{subequations}
\label{eq:fluctuation-background-connection}
\begin{align}
A_{x}^{(s)}&=\ii\left(\frac{\mu(\mathbf{r})}{2}\Gamma_{2}^{\alpha}
-s a_{x}\Gamma_{3}^{\alpha}\right)\EE_{\ff},\\
A_{y}^{(s)}&=-\ii s\left(\frac{\mu(\mathbf{r})}{2}\Gamma_{1}^{\alpha}
+a_{y}\Gamma_{3}^{\alpha}\right)\EE_{\ff}.
\end{align}
\end{subequations}
The generators and BF projectors act on their respective tensor factors,
with identities on the remaining spaces understood. In particular,
\begin{equation}
B_{\mu}^{(s)}B_{\mu}^{(s)}=2\mu^{2}(\mathbf{r})\EE_{\ff}.
\label{eq:fluctuation-background-B-squared}
\end{equation}
These expressions determine the kinetic and potential terms in
\cref{eq:general-quadratic-action} for either $\alpha=\dd,\cc$ and $s=\pm1$.

To resolve the tr-space structure while retaining the physical
integration contours, we parametrize the BF blocks as
\begin{subequations}
\label{eq:v-tr-Pauli-parametrization}
\begin{align}
v_{\bb}&=v_{\bb,0}\tau_{0}
+\ii\sum_{j=1}^{3}v_{\bb,j}\tau_{j},\\
v_{\ff}&=\ii\sum_{j=0}^{2}v_{\ff,j}\tau_{j}
+v_{\ff,3}\tau_{3},\\
v_{\fbi}&=\sum_{j=0}^{3}v_{\fbi,j}\tau_{j},\\
v_{\fb}&=\sum_{j=0}^{3}v_{\fb,j}\tau_{j}.
\end{align}
\end{subequations}
The coefficients $v_{\bb,j}$ and $v_{\ff,j}$ are real commuting
variables, whereas $v_{\fbi,j}$ and $v_{\fb,j}$ are Grassmann odd.
The explicit factors of $\ii$ implement the even-sector contours
\begin{subequations}
\label{eq:v-even-integration-contours}
\begin{align}
\widetilde v_{\bb}&=v_{\bb}^{\dagger},\\
\widetilde v_{\ff}&=-v_{\ff}^{\dagger}.
\end{align}
\end{subequations}
The symmetry constraint in \cref{eq:v-field-symmetry} fixes every
tilde block:
\begin{subequations}
\label{eq:v-tilde-BF-components}
\begin{align}
\widetilde v_{\bb}&=\tau_{2}v_{\bb}^{\T}\tau_{2},\\
\widetilde v_{\ff}&=\tau_{1}v_{\ff}^{\T}\tau_{1},\\
\widetilde v_{\fbi}&=-\ii\tau_{2}v_{\fb}^{\T}\tau_{1},\\
\widetilde v_{\fb}&=-\ii\tau_{1}v_{\fbi}^{\T}\tau_{2}.
\end{align}
\end{subequations}
Thus the tilde fields introduce no additional integration variables.
Together with $\tr(\tau_{j}\tau_{k})=2\delta_{jk}$, these relations
suffice to reduce the matrix action to its independent coefficients.

The scalar differential expressions obtained from
\cref{eq:general-quadratic-action} are related to the dimensionless
operators already defined in \cref{eq:spherical-Hessian-1} by
\begin{equation}
\begin{aligned}
\mu^{2}(\mathbf{r})\widehat O_{\rho,s}^{(a)}
&=-\left(\partial_{\mu}+\ii\rho s a a_{\mu}\right)^{2}
-\frac{a}{2}\mu^{2}(\mathbf{r}).
\end{aligned}
\label{eq:planar-Gaussian-fluctuation-operators}
\end{equation}
Here $a=0,1,2$. For $a=0$, the operator is independent of $\rho,s$ and is denoted
by $\widehat O^{(0)}$. The factor $\mu^{2}(\mathbf{r})$ is retained
explicitly in the spatial integral below. Integration by parts with
this weighted measure gives the formal transpose relation
\begin{equation}
\left(\widehat O_{\rho,s}^{(a)}\right)^{\T}
=\widehat O_{-\rho,s}^{(a)},\qquad a=1,2.
\label{eq:Gaussian-fluctuation-operator-transpose}
\end{equation}

For a diffuson instanton with $s=+$, substitution of
\cref{eq:v-tr-Pauli-parametrization,eq:v-tilde-BF-components}
into \cref{eq:general-quadratic-action} gives
\begin{widetext}
\begin{subequations}
\label{eq:channel-quadratic-actions-Pauli-coefficients}
\begin{equation}
\begin{aligned}
\delta S_{\np,\dd}[w]
&=\frac{\sigma}{4}\int\dd^{2} \boldsymbol{x}\,\mu^{2}(\mathbf{r})
\Bigg\{
\sum_{j=0}^{3}v_{\bb,j}\widehat O^{(0)}v_{\bb,j}
+\sum_{j=1}^{2}v_{\ff,j}\widehat O^{(0)}v_{\ff,j}\\
&\quad+\left(v_{\fbi,0}+v_{\fbi,3}\right)
\widehat O_{+,+}^{(1)}
\left(v_{\fbi,0}-v_{\fbi,3}\right)
-\left(v_{\fbi,1}+\ii v_{\fbi,2}\right)
\widehat O_{+,+}^{(1)}
\left(v_{\fbi,1}-\ii v_{\fbi,2}\right)\\
&\quad+\left(v_{\fb,0}+v_{\fb,3}\right)
\widehat O_{+,+}^{(1)}
\left(v_{\fb,0}-v_{\fb,3}\right)
+\left(v_{\fb,1}+\ii v_{\fb,2}\right)
\widehat O_{-,+}^{(1)}
\left(v_{\fb,1}-\ii v_{\fb,2}\right)\\
&\quad+\left(v_{\ff,3}+\ii v_{\ff,0}\right)
\widehat O_{+,+}^{(2)}
\left(v_{\ff,3}-\ii v_{\ff,0}\right)
\Bigg\}.
\end{aligned}
\label{eq:quadratic-action-Pauli-coefficients}
\end{equation}
Each operator acts on the coefficient immediately to its right;
the displayed order of Grassmann factors is retained.

For a Cooperon instanton with the same orientation, the corresponding
coefficient action is
\begin{equation}
\begin{aligned}
\delta S_{\np,\cc}[w]
&=\frac{\sigma}{4}\int\dd^{2} \boldsymbol{x}\,\mu^{2}(\mathbf{r})
\Bigg\{
\sum_{j=0}^{3}v_{\bb,j}\widehat O^{(0)}v_{\bb,j}
+\sum_{j\in\{0,3\}}v_{\ff,j}\widehat O^{(0)}v_{\ff,j}\\
&\quad+\left(v_{\fbi,0}+v_{\fbi,3}\right)
\widehat O_{-,+}^{(1)}
\left(v_{\fbi,0}-v_{\fbi,3}\right)
-\left(v_{\fbi,1}+\ii v_{\fbi,2}\right)
\widehat O_{-,+}^{(1)}
\left(v_{\fbi,1}-\ii v_{\fbi,2}\right)\\
&\quad+\left(v_{\fb,0}+v_{\fb,3}\right)
\widehat O_{+,+}^{(1)}
\left(v_{\fb,0}-v_{\fb,3}\right)
+\left(v_{\fb,1}+\ii v_{\fb,2}\right)
\widehat O_{-,+}^{(1)}
\left(v_{\fb,1}-\ii v_{\fb,2}\right)\\
&\quad+\left(v_{\ff,1}+\ii v_{\ff,2}\right)
\widehat O_{-,+}^{(2)}
\left(v_{\ff,1}-\ii v_{\ff,2}\right)
\Bigg\}.
\end{aligned}
\label{eq:cooperon-quadratic-action-Pauli-coefficients}
\end{equation}
\end{subequations}
\end{widetext}
The expressions for $s=-$ follow by replacing
$\widehat O_{\rho,+}^{(a)}$ with $\widehat O_{\rho,-}^{(a)}$.
Reassembling the Pauli coefficients into their BF blocks reproduces
\cref{eq:diffuson-Gaussian-actions,eq:cooperon-Gaussian-actions}.
In particular, the active ff components are parallel to $\tau_{3}$
in the diffuson channel and perpendicular to it in the Cooperon channel.
Both channels therefore have the scalar-operator multiplicities listed
in \cref{eq:gaussian-operator-content,tab:zero-mode-dictionary}.
Expressing the matrix-entry measure $\mathcal{D}[v',\widetilde{v}']$
in terms of the independent Pauli coefficients introduces a constant
Jacobian factor. With this factor included, the Gaussian integration
over the nonzero modes yields the fluctuation determinant in
\cref{eq:FD-2}, with the common prefactor $\sigma/4$ retained
in its operator arguments.

\section{Comparison with the Fermionic Replica Formalism}
\label[appendix]{app:comp-replica}

In this appendix, we present the semiclassical instanton analysis
of the conductivity flow within the fermionic replica formalism. This
serves both to make the technical details accessible to readers more
familiar with the replica approach and to provide an independent check
of the results obtained in the supersymmetric formulation. A further
motivation is that, while the boson-fermion cancellation underlying
the supersymmetric formulation is difficult to maintain in the presence
of electron-electron interactions, the replica formalism admits a
natural extension to interacting systems \cite{Pruisken2007:AP,Konig2013:PRB}. 
Although the present study is restricted to noninteracting electrons, 
the replica calculation may thus serve as a starting point for extending 
our analysis of nonperturbative effects to interacting systems.

In the fermionic replica formulation, the Gaussian fluctuation operators
have the same eigensystems as their supersymmetric counterparts in
\cref{subsec:gaussian-fluctuation}. The multiplicities of the fluctuation modes and the integration
measure over the collective coordinates, however, depend on the embedding
of the instanton in replica space. Particular care is required in
taking the replica limit, where the vanishing angular volumes are
compensated by the singular normalization of the current-current correlator.
We therefore combine these factors at finite replica numbers before
taking their analytic continuation to zero.

With $m$ retarded and $n$ advanced replicas, time-reversal doubling
yields $p=2m$ and $q=2n$. The replica limit is subsequently taken
as $m=n\to0^{+}$. The compact target space is $G/K=\mathrm{O}(p+q)/[\mathrm{O}(p)\times\mathrm{O}(q)]$.
In the retarded--advanced basis, $\Lambda=\diag\{\Id_{p},-\Id_{q}\}$,
$C_{0}=\Id_{m+n}\otimes\tau_{1}$, and $\mathcal{C}_{0}=\Lambda C_{0}$.
The field obeys $Q^{\dagger}=Q$, $Q^{2}=\Id_{p+q}$, and $\overline{Q}\equiv\mathcal{C}^{\T}_{0}Q^{\T}\mathcal{C}_{0}=Q$.
The compact fermionic block enters the supertrace in \cref{eq:problem-action} with
a minus sign, so the replica action takes the form
\begin{equation}
S\left[Q\right]=\frac{\sigma}{16}\Tr\left[\left(\nabla Q\right)^{2}\right]+\eta\Tr\left(\Id_{p+q}-\Lambda Q\right)-\ii\theta N\left[Q\right]\label{eq:appc-action}
\end{equation}
Here $\Tr X=\int\dd^{2}\boldsymbol{x}\,\tr X$, where $\tr$ is the
ordinary internal trace over the RA, replica, and tr spaces. The frequency
term vanishes at the reference vacuum $\Lambda$. $N[Q]\in\{0,1\}$
is the stable $\mathbb{Z}_{2}$ index of the matrix field $Q$ on
the compactified plane. At finite replica numbers, expectation values
are normalized by the partition function $\mathcal{Z}_{\eta}=\int\mathcal{D}Q\,\ee^{-S[Q]}$.
We take the thermodynamic limit at fixed $\eta>0$ before sending
$\eta$ to zero.

\subsection{$G$-invariant Kubo Formulas}

To make direct contact with the response functions in \cref{eq:Kubo-2a,eq:Kubo-2b}, we apply the twist of \cref{eq:Kubo-background-field} within a single retarded--advanced
replica pair, with the generators $\Gamma_{1}$ and $\Gamma_{2}$
chosen as in \cref{eq:diffuson-generators} or \cref{eq:cooperon-generators}. The twist $\mathcal{U}=\exp[\ii(j_{1}x\Gamma_{1}+j_{2}y\Gamma_{2})]$
enters the action through covariant derivatives with the connection
$\mathcal{U}\nabla_{\mu}\mathcal{U}^{-1}$, thereby coupling to the
current $J_{\mu}=Q\nabla_{\mu}Q$. In terms of the integrated current
$\mathcal{J}_{\mu}=\int\dd^{2}\boldsymbol{x}\,J_{\mu}$ , the Kubo formulas
in the replica formalism read \begin{subequations}
\label{eq:Kubo-replica}
\begin{align}
\begin{split}
\tsg
=&-\frac{\sigma}{8\Omega}\left\langle \Tr\left(\Gamma_{1}Q\Gamma_{1}Q-\Gamma^{2}_{1}\right)\right\rangle_{\eta} \\
&+\frac{\sigma^{2}}{32\Omega}\left\langle\left[\tr\left(\Gamma_{1}\mathcal{J}_{x}\right)\right]^{2}\right\rangle _{\eta},
\end{split}
\label{eq:Kubo-a-replica}
\\
\begin{split}
\ttheta
=&\theta-\frac{\pi\sigma}{4\Omega}\left\langle \tr\left(\Gamma_{3}\epsilon_{\mu\nu}x_{\mu}\mathcal{J}_{\nu}\right)\right\rangle_{\eta} \\
&+\frac{\ii\pi\sigma^{2}}{16\Omega}\left\langle \tr\left(\Gamma_{1}\mathcal{J}_{x}\right)\tr\left(\Gamma_{2}\mathcal{J}_{y}\right)\right\rangle_{\eta}.
\end{split}
\label{eq:Kubo-b-replica}
\end{align}
\end{subequations}

The response formulas in \cref{eq:Kubo-replica} are independent of
the particular choice of replica channels. To make this property explicit,
we now recast the conductivity in terms of $G$-invariant traces.
For this purpose, we decompose the generators of $G=\OO(p+q)$ into
two sets according to their commutation relations with $\Lambda$.
The generators $\Gamma_{i}$ that anticommute with $\Lambda$ span
the tangent space to $G/K$ at the reference configuration $Q=\Lambda$,
whereas those commuting with $\Lambda$, denoted by $\gamma_{i}$,
generate the stabilizer $K=\mathrm{O}(p)\times\mathrm{O}(q)$. We
choose these generators to satisfy
\begin{equation}
\begin{aligned}\left\{ \Gamma_{i},\Lambda\right\} = & 0,\qquad\tr\left(\Gamma_{i}\Gamma_{j}\right)=4\delta_{ij},\\
i,j= & 1,\cdots,pq,\\[6pt]
\left[\gamma_{k},\Lambda\right]= & 0,\qquad\tr\left(\gamma_{k}\gamma_{l}\right)=4\delta_{kl},\\
k,l= & 1,\cdots,\frac{p(p-1)+q(q-1)}{2}.
\end{aligned}
\label{eq:appc-generator-normalization}
\end{equation}
By virtue of the global $K$ symmetry, any normalized tangent generator
$\Gamma_{i}$ yields the same longitudinal response in \cref{eq:Kubo-a-replica}.
In contrast, a twist generated by $\gamma_{i}$ can be eliminated
by a local change of integration variables that leaves both the boundary
condition and the frequency regulator intact, and hence gives rise
to a vanishing response. This allows us to extend the sum over the
tangent generators to the complete set of generators of $G$, which
we collectively denote by $L^{A}$. The advantage of doing so is that
the resulting sums can be evaluated explicitly by means of the Fierz
identity
\begin{equation}
\sum_{A}L^{A}_{ij}L^{A}_{kl}=2\left(\delta_{il}\delta_{jk}-C_{0,ik}C_{0,jl}\right),
\label{eq:appc-fierz}
\end{equation}
which implies, in particular, the Casimir relation for $\mathfrak{so}(p+q)$
\begin{equation}
\sum_{A}\left(L^{A}\right)^{2}=2\left(p+q-1\right)\Id_{p+q}.
\label{eq:appc-casimir}
\end{equation}
and the contraction identity
\begin{equation}
\sum_{A}\tr\left(L^{A}X\right)\tr\left(L^{A}Y\right)=2\tr\left(XY-\overline{X}Y\right).
\label{eq:appc-trace-contraction}
\end{equation}
Making use of the constraints $\overline{Q}=Q$, $Q^{2}=\Id_{p+q}$,
and $\tr Q=p-q$, we find
\begin{equation}
\sum_{A}\tr\left[L^{A}QL^{A}Q-\left(L^{A}\right)^{2}\right]=-8pq.
\label{eq:appc-diamagnetic-contraction}
\end{equation}
Similarly, the property $\overline{\mathcal{J}_{\mu}}=-\mathcal{J}_{\mu}$
of the integrated current gives
\begin{equation}
\sum_{A}\left[\tr\left(L^{A}\mathcal{J}_{\mu}\right)\right]^{2}=4\tr\left(\mathcal{J}^{2}_{\mu}\right).
\label{eq:appc-current-contraction}
\end{equation}
Substituting these relations into the response formula, dividing by
$pq$, and averaging over the two spatial directions, we arrive at
the manifestly $G$-invariant expression for the longitudinal conductivity,
\begin{equation}
\tsg=\sigma+\frac{\sigma^{2}}{16pq\Omega}\sum_{\mu=x,y}\left\langle \tr\left(\mathcal{J}^{2}_{\mu}\right)\right\rangle _{\eta}.\label{eq:appc-invariant}
\end{equation}

For the second response formula in \cref{eq:Kubo-b-replica}, we exploit
the global $K$ symmetry by simultaneously rotating the two source
generators, $\Gamma^{(k)}_{s}=k\Gamma_{s}k^{-1}$ ($s=1,2$), with
$k\in K$. Since the kinetic contribution to the mixed response is
bilinear in the source generators, its average over $K$ can be evaluated
using the identity
\begin{equation}
\int_{K}\mathcal{D}k\,\Gamma^{(k)}_{1}\otimes\Gamma^{(k)}_{2}=\frac{\tr(\Gamma_{1}\Gamma_{2})}{4pq}\sum^{pq}_{i=1}\Gamma_{i}\otimes\Gamma_{i},
\label{eq:appc-source-average}
\end{equation}
where $\mathcal{D}k$ is the normalized Haar measure. It follows immediately
that the commutator of the two source generators vanishes upon averaging,
so that the first term in \cref{eq:Kubo-b-replica} drops out. To
evaluate the remaining current-current contribution, we note that
the tangent generators project onto the off-diagonal component of
the integrated current, $\ensuremath{\mathcal{J}_{\mu,\perp}=(\mathcal{J}_{\mu}-\Lambda\mathcal{J}_{\mu}\Lambda)/2}$.
The corresponding contraction identity reads
\begin{equation}
\sum^{pq}_{i=1}\tr\left(\Gamma_{i}\mathcal{J}_{x}\right)\tr\left(\Gamma_{i}\mathcal{J}_{y}\right)=4\tr\left(\mathcal{J}_{x,\perp}\mathcal{J}_{y,\perp}\right).
\label{eq:appc-mixed-current-contraction}
\end{equation}
Antisymmetrizing with respect to the spatial indices, we thus obtain
\begin{equation}
\delta\widetilde{\theta}=\frac{\ii\pi\sigma^{2}\tr\left(\Gamma_{1}\Gamma_{2}\right)}{32pq\Omega}\left\langle \tr\left[\mathcal{J}_{x,\perp},\mathcal{J}_{y,\perp}\right]\right\rangle _{\eta}=0.\label{eq:appc-invariant-theta}
\end{equation}
The kinetic contribution to the topological angle therefore vanishes
identically at finite replica numbers, prior to taking the replica
limit. We have not been able to derive the corresponding $G$-invariant 
response formulas in \cref{eq:Kubo-2} within the supersymmetric formalism.

Evaluating \cref{eq:appc-invariant} to leading perturbative
order, we obtain
\begin{equation}
\delta\sigma_{{\rm p}}=-\frac{p+q-2}{2\pi}\ln\left(L/\ell\right),
\label{eq:appc-perturbative-conductivity}
\end{equation}
where $\ell$ is the microscopic length at which the bare conductivity
is defined, and $L$ the infrared cutoff.

\subsection{Fluctuations about the Instanton}

In the semiclassical regime $\sigma\gg1$, the leading nonperturbative
contribution is obtained by expanding about the instanton saddle point
constructed in \cref{sec:top-AII}. Exploiting replica symmetry, we embed the
instanton in the subspace spanned by the first retarded and first
advanced replicas. Following the parametrization of \crefrange{eq:background-field-decomposition}{eq:v-field-symmetry},
we write $Q=U^{-1}(w+\Lambda\sqrt{1-w^{2}})U$. The fluctuation matrix
$w$ is off-diagonal in the retarded--advanced space. Its upper off-diagonal
block $v$ is an $m\times n$ array of $2\times2$ matrices acting
in the tr space, while the lower block is fixed by the symmetry constraints
to be $\ensuremath{-\widetilde{v}=v^{\dagger}}$, with $\widetilde{v}=(\Id_{n}\otimes\tau_{1})v^{\T}(\Id_{m}\otimes\tau_{1})$.

The diffuson and Cooperon instantons differ in the relative sign of
the connections acting on the retarded and advanced indices. We encode
this distinction by $\chi_{\mathrm{d}}=1$ and $\chi_{\mathrm{c}}=-1$
and denote the winding orientation by $s=\pm1$. To resolve the fluctuation
modes according to their charges, we introduce the projectors $P_{\rho}=(\tau_{0}+\rho\tau_{3})/2$,
with $\rho=\pm1$, and define the quadratic forms
\begin{equation}
\mathcal{B}^{\left(a\right)}_{\rho,s}\left[X\right]=\frac{\sigma}{8}\Tr\left[\mu^{2}\left({\bf r}\right)X\widehat{O}^{\left(a\right)}_{\rho,s}X^{\dagger}\right],
\label{eq:appc-quadratic-form}
\end{equation}
for the charged modes ($a=1,2$), with the corresponding neutral form
denoted by $\mathcal{B}^{(0)}$. Since the instanton is embedded in
the first retarded and first advanced replicas, the connection acts
on $v_{ij}$ by left multiplication for $i=1$ and by right multiplication
for $j=1$. Setting $\chi=\chi_{\alpha}$ and denoting the neutral
component of $v_{11}$ by $X_{0}=\sum_{\rho}P_{\rho}v_{11}P_{-\chi\rho}$,
we decompose the quadratic action $\delta S_{\np,\alpha,s}=\sum^{2}_{a=0}\delta S^{(a)}_{\np,\alpha,s}$
into the three fluctuation sectors:
\begin{equation}
\begin{aligned}\delta S^{\left(0\right)}_{\np,\alpha,s} & =\sum_{i>1,j>1}\mathcal{B}^{\left(0\right)}\left[v_{ij}\right]+\mathcal{B}^{\left(0\right)}\left[X_{0}\right],\\
\delta S^{\left(1\right)}_{\np,\alpha,s} & =\sum_{\rho=\pm1}\left\{ \sum_{i>1}\mathcal{B}^{\left(1\right)}_{\chi\rho,s}\left[v_{i1}P_{\rho}\right]+\sum_{j>1}\mathcal{B}^{\left(1\right)}_{\rho,s}\left[P_{\rho}v_{1j}\right]\right\} ,\\
\delta S^{\left(2\right)}_{\np,\alpha,s} & =\sum_{\rho=\pm1}\mathcal{B}^{\left(2\right)}_{\rho,s}\left[P_{\rho}v_{11}P_{\chi\rho}\right].
\end{aligned}
\label{eq:appc-gaussian}
\end{equation}

For both the diffuson and Cooperon instantons, the scalar fluctuation
operators entering \cref{eq:diffuson-Gaussian-actions,eq:cooperon-Gaussian-actions}
and their spectra are specified in
\crefrange{eq:spherical-Hessian-1}{eq:collective-zero-mode-dictionary}. The number $c_{a}$ of independent real fluctuation
amplitudes associated with each operator and the corresponding zero-mode
degeneracy are summarized in \cref{tab:counting-replica}
\begin{table}
\centering
\begin{tabular}{ccc}
\toprule 
Operator & Multiplicity $c_{a}$ & Zero-mode degeneracy\tabularnewline
\midrule
\midrule 
$\widehat{O}^{\left(0\right)}$ & $\left(p-2\right)\left(q-2\right)+2$ & $1$\tabularnewline
\midrule 
$\widehat{O}^{\left(1\right)}$ & $2\left(p+q-4\right)$ & $2$\tabularnewline
\midrule 
$\widehat{O}^{\left(2\right)}$ & $2$ & $3$\tabularnewline
\bottomrule
\end{tabular}
\caption{Counting of zero modes in the fermionic replica formalism.}
\label{tab:counting-replica}
\end{table}

The multiplicities satisfy $\sum^{2}_{a=0}c_{a}=pq$, as required
by the dimension of the target space. The total number of real zero
modes is thus 
\begin{equation}
N_{\mathrm{zm}}=\sum^{2}_{a=0}(a+1)c_{a}=pq+2(p+q)-4.
\label{eq:appc-zero-mode-count}
\end{equation}

The zero modes of the fluctuation operators correspond to the collective
coordinates of the instanton. At fixed center $\boldsymbol{x}_{0}$,
size $\lambda$, and winding orientation, the instanton configuration
is invariant under simultaneous rotations of the two active planes
and independent rotations in the spectator subspaces. The corresponding
stabilizer is $H=\mathrm{O}(p-2)\times\mathrm{O}(q-2)\times\mathrm{SO}(2)$,
and the instanton manifold is $\mathbb{C}\times\mathbb{R}_{+}\times G/H$.
The coset $G/H$ admits the local factorization
\begin{equation}
\begin{aligned}G/H\simeq & \frac{\mathrm{O}\left(p+q\right)}{\mathrm{O}\left(p\right)\times\mathrm{O}\left(q\right)}\\
 & \times\left[\frac{\mathrm{O}\left(p\right)}{\mathrm{O}\left(p-2\right)\times\mathrm{SO}\left(2\right)}\right]\left[\frac{\mathrm{O}\left(q\right)}{\mathrm{O}\left(q-2\right)\times\mathrm{SO}\left(2\right)}\right]\\
 & \times\mathrm{SO}\left(2\right),
\end{aligned}
\label{eq:appc-instanton-orbit}
\end{equation}
Fixing the asymptotic vacuum restricts the internal orbit to $K/H$,
thereby eliminating the $pq$ rotations associated with $G/K$. The
remaining collective coordinates comprise two translations, a dilation,
a relative phase, and $2(p-2)+2(q-2)$ rotations of the active planes
within the respective replica sectors. The numbers of collective coordinates
with and without fixing the asymptotic vacuum are therefore $N_{\mathrm{fixed}}=2(p+q)-4$
and $N_{\mathrm{full}}=pq+2(p+q)-4$, respectively. The equality $N_{\mathrm{full}}=N_{\mathrm{zm}}$
confirms that the fluctuation spectrum accounts for all collective
coordinates of the instanton in either channel.

\subsection{Collective-Coordinate Measure, Fluctuation Determinant, and Nonperturbative Conductivity Correction}

The derivation of the integration measure over the instanton moduli
space closely parallels that in the supersymmetric formulation. We
therefore omit the intermediate steps and summarize the essential
results. The measure $\dd\Omega_{0}$ associated with translations,
dilations, and the relative phase is identical to that in \cref{eq:instanton-translation-scale-phase-measure}.

The remaining internal rotations specify an oriented two-plane in
each replica sector. For $r=p,q$, the corresponding $2(r-2)$ tangent
directions share the profile $e_{0}$ and the metric coefficient $\langle e^{2}_{0}\rangle/2$.
The replica counterparts of the odd factor in \cref{eq:odd-coset-induced-measure} are thus given by
\begin{equation}
\dd\Omega_{1,r}=\left(\frac{\left\langle e^{2}_{0}\right\rangle }{2\pi}\right)^{r-2}\mathcal{D}\left[\frac{\mathrm{O}(r)}{\mathrm{O}(r-2)\times\mathrm{SO}(2)}\right],\label{eq:appc-grass}
\end{equation}

The contribution of the vacuum rotations to the instanton measure
is normalized with respect to its counterpart in the trivial sector.
With the generator normalization above, all $pq$ vacuum rotations
in the trivial sector have the same metric coefficient $\langle1\rangle$.
In the instanton sector, the metric coefficients are instead $\langle1\rangle$,
$\langle|e_{1}|^{2}\rangle$, and $\langle|e_{1}|^{4}\rangle$, with
multiplicities $c_{0}$, $c_{1}$, and $c_{2}$, respectively. The
corresponding integration measures are thus given by
\begin{equation}
\begin{aligned}\dd\Omega^{{\rm I}}_{2}= & \pi^{-pq/2}\left\langle 1\right\rangle ^{c_{0}/2}\left\langle \left|e_{1}\right|^{2}\right\rangle ^{p+q-4}\\
 & \times\left\langle \left|e_{1}\right|^{4}\right\rangle \mathcal{D}\left[\frac{\mathrm{O}\left(p+q\right)}{\mathrm{O}\left(p\right)\times\mathrm{O}\left(q\right)}\right],\\
\dd\Omega^{0}_{2}= & \left(\left\langle 1\right\rangle /\pi\right)^{pq/2}\mathcal{D}\left[\frac{\mathrm{O}\left(p+q\right)}{\mathrm{O}\left(p\right)\times\mathrm{O}\left(q\right)}\right].
\end{aligned}
\label{eq:appc-vacuum-measures}
\end{equation}

The angular integral over $G/K$ cancels from the vacuum-normalized
invariant response on the sphere. At fixed $\eta>0$ the frequency
term pins the asymptotic vacuum in the thermodynamic limit [\crefrange{eq:finite-eta-instanton-action}{eq:constrained-instanton-Q}].

The Gaussian integration over the nonzero modes is performed using
the same Pauli--Villars regularization scheme as in the supersymmetric
calculation. Taking into account the multiplicities of the fluctuation
modes, we obtain the replica counterpart of \cref{eq:FD-7},
\begin{equation}
\ee^{D_{{\rm reg}}}=\frac{27}{8}\ee^{2-3(p+q)/2}\left(\sigma\mathscr{M}\right)^{p+q-2}.
\label{eq:appc-fluctuation-determinant}
\end{equation}
Combining the regularized fluctuation determinant with the collective-coordinate
measure, we arrive at the normalized instanton contribution to the
partition function,
\begin{equation}
\begin{aligned}\frac{\mathcal{Z}_{\mathrm{I}}}{\mathcal{Z}_{0}}= & \frac{\left\langle e^{2}_{0}|e_{1}|^{2}\right\rangle \left\langle e^{4}_{0}\right\rangle \left\langle |e_{1}|^{4}\right\rangle }{\pi^{2}\left\langle 1\right\rangle }
\left(\frac{\left\langle e^{2}_{0}\right\rangle \left\langle |e_{1}|^{2}\right\rangle }{2\pi\left\langle 1\right\rangle }\right)^{p+q-4}\\
& \times\int\prod_{r=p,q}\mathcal{D}\left[\frac{\mathrm{O}\left(r\right)}{\mathrm{O}\left(r-2\right)\times\mathrm{SO}\left(2\right)}\right]\\
& \times\int\frac{\dd\lambda}{\lambda^{3}}\dd^{2}\boldsymbol{x}_{0}\dd\phi\,\ee^{-2\pi\sigma+\ii s\theta+D_{{\rm reg}}}\\
= & \frac{8\pi^{p+q-3}\ee^{2-3(p+q)/2}}{\Gamma\left(p-1\right)\Gamma\left(q-1\right)}\\
& \times\int\frac{\dd\lambda}{\lambda^{3}}\dd^{2}\boldsymbol{x}_{0}\,\sigma^{p+q-2}\ee^{-2\pi\sigma\left(\mathscr{M}\right)+\ii s\theta}.
\end{aligned}
\label{eq:appc-instanton-partition-function}
\end{equation}
In obtaining the second equality, we have used the normalization integral
of the coset volumes
\begin{equation}
\int\mathcal{D}\left[\frac{\mathrm{O}\left(r\right)}{\mathrm{O}\left(r-2\right)\times\mathrm{SO}\left(2\right)}\right]=\frac{2\left(2\pi\right)^{r-2}}{\Gamma\left(r-1\right)}.
\label{eq:appc-coset-volume}
\end{equation}

We now return to the $G$-invariant Kubo formula in \cref{eq:appc-invariant}.
To leading semiclassical order, the nonperturbative correction to
the conductivity is obtained by evaluating the current-current term
on the instanton saddle point and integrating over the collective
coordinates with the weight derived above. Using the classical instanton
result $\sum_{\mu=x,y}\tr\left(\mathcal{J}^{2}_{\mu}\right)=-8(4\pi\lambda)^{2},$
we find
\begin{equation}
\begin{aligned}
\delta\sigma_{\np}\simeq 
-\mathscr{C}_{p,q}\cos\theta\int\frac{\dd\lambda}{\lambda}\sigma^{p+q}\ee^{-2\pi\sigma\left(\lambda\right)}.
\end{aligned}
\label{eq:appc-nonperturbative-conductivity}
\end{equation}
In writing the coefficient
\begin{equation}
\mathscr{C}_{p,q}=\frac{256\ee^{2-3(p+q)/2}\left(p-1\right)\left(q-1\right)}{\pi^{1-p-q}\Gamma\left(p+1\right)\Gamma\left(q+1\right)},
\label{eq:appc-instanton-prefactor}
\end{equation}
we have combined the factor $1/(pq)$ in the $G$-invariant Kubo formula
with the analytically continued coset volumes. The resulting expression
is regular in the replica limit, despite the singular behavior of
the individual factors. Combining the perturbative and nonperturbative
corrections and expressing the result in terms of the running conductivity
$\tsg$, we obtain the beta function
\begin{equation}
\beta_{p,q}\left(\tsg,\theta\right)=-\frac{p+q-2}{2\pi\tsg}-\mathscr{C}_{p,q}\tsg^{p+q-1}\ee^{-2\pi\tsg}\cos\theta.
\label{eq:appc-beta-function}
\end{equation}
Taking the replica limit $m=n\to0^{+}$, we recover the nonperturbative
beta function obtained within the supersymmetric formulation, \cref{eq:intro-instanton-beta}.

\bibliographystyle{bpsrev-v2}
\bibliography{ms-ref}

\end{document}